\documentclass[reqno,oneside,12pt]{amsart}

\newcommand{\theabstract}{%
We study the continuum limit of density-of-states spectral observables for
one-dimensional finite-difference Schr\"odinger operators with periodic cosine
potential. For lattice spacing $\ep$ with $\ep^{-1} \in \mathbb N$ and the corresponding continuum
Mathieu operator, we prove a second-order error bound, uniform on compact
energy intervals, for $C^1$ observables with suitable decay of the kernel
and its derivative. The proof uses Bloch decompositions, eigenvalue
comparison by the min--max principle, and a low-/high-energy splitting.
For the free Laplacian, explicit density-of-states formulas yield convergence
bounds without assumptions on the derivative, including a sharp logarithmic
borderline and a nonzero second-order asymptotic coefficient.
Numerical experiments for the free Laplacian and the Mathieu operator
confirm the analytical results and probe the
sharpness of the decay and regularity hypotheses as well as the scaling
with the Lorentzian width.
}

\usepackage{bm, braket, amsmath, amssymb, mathtools, mathrsfs, microtype, enumitem, cite}
\usepackage[hang,flushmargin]{footmisc}
\usepackage{graphicx}
\usepackage{tikz}
\usetikzlibrary{arrows.meta,positioning}
\usepackage{placeins}
\usepackage[colorlinks=true, allcolors=blue]{hyperref}
\renewcommand{\leq}{\leqslant}
\renewcommand{\geq}{\geqslant}

\DeclareMathOperator*{\Tr}{Tr}
\newcommand{\ep}{\varepsilon}

\newcommand{\R}{\mathbb R}
\newcommand{\Z}{\mathbb Z}
\newcommand{\C}{\mathbb C}

\newcommand{\dist}{\operatorname{dist}}

\newtheorem*{fact*}{Fact}
\newtheorem{theorem}{Theorem}[section]
\newtheorem*{theorem*}{Theorem}

\newtheorem{lemma}[theorem]{Lemma}
\newtheorem{prop}[theorem]{Proposition}
\newtheorem{corollary}[theorem]{Corollary}

\theoremstyle{remark}
\newtheorem{rem}{Remark}
\newtheorem{as}{Assumption}
\newenvironment{remark}{\begin{rem}}{\end{rem}}

\numberwithin{equation}{section}

\usepackage{geometry}
\usepackage{cleveref}
\crefformat{equation}{\textup{(#2#1#3)}}
\crefrangeformat{equation}{(#3#1#4) to (#5#2#6)}
\crefformat{section}{\S#2#1#3} 
\crefformat{subsection}{\S#2#1#3}
\crefformat{subsubsection}{\S#2#1#3}
\crefformat{theorem}{Theorem~#2#1#3}
\Crefformat{theorem}{Theorem~#2#1#3}
\crefname{rem}{remark}{remarks}
\Crefname{rem}{Remark}{Remarks}
\crefformat{lemma}{Lemma~#2#1#3}
\crefformat{example}{Example~#2#1#3}
\crefformat{prop}{Proposition~#2#1#3}
\crefformat{corollary}{Corollary~#2#1#3}
\crefformat{figure}{Fig.~#2#1#3}

\title[Second-order convergence of Mathieu spectral observables]{Second-order discrete-to-continuum convergence\\of spectral observables for Mathieu operators}
\author{Lanqi Guo}
\address{
School of Mathematics, University of Minnesota Twin Cities, Minneapolis, MN 55455
}
\email{guo00774@umn.edu}
\author{Jack Thomas}
\address{
School of Mathematics, University of Minnesota Twin Cities, Minneapolis, MN 55455
}
\email{thom9218@umn.edu}
\date{\today}

\begin{document}

\begin{abstract}
    \theabstract
\end{abstract}

\maketitle

\thispagestyle{empty}

\section{Introduction}

We consider the \emph{discrete Mathieu operator} on
$\ell^2(\ep\mathbb Z)$: for $\lambda\geq 0$,
\begin{align}
    (H_{\rm d,\ep}\psi)(x)
    := -\frac{\psi(x-\ep)-2\psi(x)+\psi(x+\ep)}{\ep^2}
    +2\lambda\cos(2\pi x)\psi(x).
    \label{eq:math}
\end{align}
For $\lambda=0$, one obtains a discrete Laplacian.
Throughout the paper, we take $\ep^{-1}\in\mathbb N$;
when $\lambda\neq 0$, this ensures that the lattice
potential has period one. The corresponding continuum
Mathieu operator is
\begin{align}
    (H_{\rm c}\psi)(x)
    :=-\psi''(x)+2\lambda\cos(2\pi x)\psi(x)
\end{align}
acting on $H^2(\mathbb R)\subset L^2(\mathbb R)$,
where it is self-adjoint and bounded below.

For a test function (or smearing kernel)
$O:\mathbb R\to\mathbb C$, we study the
discrete-to-continuum convergence of the
\emph{spectral observables}
\begin{align}
    \mathcal O_\ep(E)
    :=(O\star\rho_\ep)(E)
    :=\int_{\mathbb R}
        O(E-E')\,\mathrm d\rho_\ep(E'),
\end{align}
where $\rho_\ep$ is the density-of-states (DOS)
measure of $H_{\rm d,\ep}$, defined on bounded
Borel sets $A\subset\mathbb R$ by
\[
    \rho_\ep(A)
    :=\Tr\left[
        \chi_{[0,1)}
        \bm 1_A(H_{\rm d,\ep})
        \chi_{[0,1)}
    \right].
\]
Similarly, let $\rho$ denote the density-of-states
measure of $H_{\rm c}$, and set
$\mathcal O:=O\star\rho$.
Under the decay assumptions of
Theorem~\ref{thm:1}, these integrals
converge absolutely.

The density-of-states measure records the spectral
weight per physical unit length. In particular,
the conventional per-site tight-binding DOS
measure is $\rho_\ep^{\rm site}=\ep\rho_\ep$,
so that $\rho_\ep(\R)=N=\ep^{-1}$;
with the present normalization, no explicit
rescaling factor is needed in the continuum limit.
Since the density of states of one-dimensional
periodic operators typically exhibits singularities
at spectral band edges, we study convergence
through the regularized observables
$\mathcal O_\ep=O\star\rho_\ep$.
In the periodic setting, Bloch theory
provides representations of these observables
through the spectra of quasiperiodic fibers,
as reviewed in \cite{Kuchment1993}.
This allows us to compare the discrete and
continuum observables through their fiber
eigenvalues. 
In this paper, we consider a wide class of spectral observables that include the Lorentzian %$L_\eta(x) := \frac1\pi \frac\eta{\eta^2 + x^2}$ ($\eta>0$) 
and Gaussian smearing kernels.

Discrete-to-continuum limits of lattice
Schr\"odinger operators have been studied
through operator and resolvent estimates;
see \cite{NakamuraTadano2021,IsozakiJensen2022}.
Density-of-states and related spectral observables
are central in mathematical electronic structure,
including the work on incommensurate systems in
\cite{MassattLuskinOrtner2017,MassattCarrLuskinOrtner2018}
and the locality of spectral quantities in
\cite{LoringLuWatson2021}.
More recently, numerical schemes for spectral
densities of multiscale Schr\"odinger operators
were investigated in
\cite{CancesMassattMengPolackQuan2025}.
Classical second-order finite-difference eigenvalue
estimates for Sturm--Liouville problems, including
periodic boundary conditions, were studied in
\cite{PaineDeHoogAnderssen1981,Andrew1989}.

% \jt{I think this is repeated in the next paragraph}
% Here we combine Bloch-fiber eigenvalue comparisons, uniformly in the Bloch parameter and with explicit eigenvalue-index dependence, with high-energy tail estimates to control density-of-states observables.

For the discrete and continuum Mathieu operators
considered here, \cite{HofhanselWatson2025}
proved convergence of the Lorentzian-regularized
density of states, with an $O(\ep^{1/11})$
estimate at each fixed energy.
Their analysis uses a periodic Bloch-fiber
construction with $N=\ep^{-1}\in\mathbb N$.
In the same commensurate setting, we prove
$O(\ep^2)$ convergence uniformly on compact
energy intervals for a broader class of $C^1$
kernels. The argument uses the quadratic
approximation of the discrete kinetic energy
on low Fourier modes, together with a
min--max comparison and high-energy decay
of the observable.

We also establish explicit derivative-free
bounds in the free case. For the free Laplacian,
the accumulation of the density-of-states
approximation error over an expanding energy
range produces a logarithmic correction at
the critical decay exponent $s=3/2$,
whereas faster decay gives second-order convergence.
Numerical experiments for the free Laplacian
and the Mathieu potential with $\lambda=8$
confirm the analytic benchmarks and investigate
decay, kernel regularity, and the dependence
on the Lorentzian width $\eta$.

The main results are stated in \Cref{sec:results},
followed by numerical experiments in \Cref{sec:numerics}
and proofs in \Cref{sec:proofs}. The Appendix records
an alternative Combes--Thomas boundary estimate.

\subsection{Notation}
For the convenience of the reader, we collect the main notation:
\begin{itemize}
    \item $\braket{x}:=\sqrt{1+|x|^2}$ denotes the smoothed absolute value.
    \item $\ep=N^{-1}$, $N\in\mathbb N$, is the lattice spacing;
    $\lambda\geq0$ is the fixed potential parameter.
    \item $\Gamma^\star=[-\pi,\pi)$ is the (first) Brillouin zone, and
    $q_n=\xi+2\pi n$ denotes the Fourier frequency in its $\xi$-fiber.
    \item $\ep_j(A)$ is the $j$-th eigenvalue of the self-adjoint
    operator with compact resolvent, $A$, ordered increasingly and counted
    with multiplicity.
    \item $\rho_\ep,\rho$ denote DOS measures; $\mathcal O_\ep,\mathcal O$
    their corresponding spectral observables.
    \item $f \lesssim g$ denotes that $f \leq C g$ for some constant $C$ that does not depend on $x$, $\ep$, $N$, $j$, and $\xi$.
\end{itemize}

\section{Main results}
\label{sec:results}

\begin{theorem}
\label{thm:1}
Fix $\lambda\geq0$. Suppose that $O\in C^1(\R;\C)$ with $|O(x)|
\lesssim \braket{x}^{-\frac32}$ and $|O'(x)| \lesssim
\braket{x}^{-(\frac52+\delta)}$ for some $\delta > 0$.
Then, for all compact sets $K\subset\mathbb R$, there exist $C_K,\ep_0>0$ such that
\[
    \|\mathcal O_\ep-\mathcal O\|_{L^\infty(K)}
    \le
    C_K\ep^2
\]
for all $0<\ep<\ep_0$ with $\ep^{-1}\in\mathbb N$.
\end{theorem}

\begin{proof}[Sketch of the proof]
    The Bloch decomposition expresses the observables in terms of
    the eigenvalues of the corresponding fibers. We compare the
    low-energy eigenvalues by a chain of approximations, using
    the min--max principle, and control the remaining high-energy
    terms by the decay of $O$. The details are given in \Cref{sec:proofs}, below.
\end{proof}

\begin{remark}
\label{rem:decay}
    More generally, by tracking the decay estimates in the proof,
    if $O\in C^1(\R;\C)$ satisfies $|O(x)|\lesssim
    \braket{x}^{-s}$ and
    $|O'(x)|\lesssim \braket{x}^{-(s+1)}$
    for some $s>\frac12$, then
    $\mathcal O_\ep\to\mathcal O$ uniformly on compact sets, with
    %\[
    $\|\mathcal O_\ep-\mathcal O\|_{L^\infty(K)}\leq C_K r_s(\ep)$,
    %\]
    where, for sufficiently small $\ep$,
    \begin{equation}
    r_s(\ep) :=
    \begin{cases}
        \ep^{2s-1}, & \text{if } \frac12<s<\frac32,\\[2pt]
        \ep^2\log(1/\ep), & \text{if } s=\frac32,\\[2pt]
        \ep^2, & \text{if } s>\frac32.
    \end{cases}
    \label{eq:decay-rates}
    \end{equation}
    The stronger derivative assumption in \Cref{thm:1}
    gives the stated second-order rate. See \Cref{sec:general-observables} for the details.
\end{remark}

\begin{remark}[Laplacian]
\label{rem:laplacian}
    The assumption on the derivative of $O$ is unnecessary for
    the Laplacian if one instead assumes $O\in C(\R;\C)$ and
    $|O(x)|\lesssim\braket{x}^{-s}$ for some $s>\frac12$.
    Indeed, the density-of-states measures of the free operators
    are absolutely continuous with respect to Lebesgue measure,
    with densities: for $t > 0$
    \begin{align}
        \rho_\ep(t) &=\frac{1}{\pi\sqrt{t}\sqrt{4-\ep^2t}} \bm 1_{(0,4\ep^{-2})}(t)
        %\quad 0<t<4\ep^{-2}
        \qquad \text{and} \qquad
        \rho(t) =\frac{1}{2\pi\sqrt{t}}. %,\quad t>0,
    \end{align}
    For every compact $K\subset\R$, we obtain
    %\[
    $\|\mathcal O_\ep-\mathcal O\|_{L^\infty(K)}\leq C_K r_s(\ep)$ 
    %\]
    with $r_s$ as in \eqref{eq:decay-rates}, without any bound on
    $O'$. In particular, $s>\frac32$ gives an $O(\ep^2)$
    estimate, while at $s=\frac32$ the logarithm cannot in
    general be removed. For $s>\frac32$ this second-order
    rate is attained by the positive kernels
    $O(x)=\braket{x}^{-s}$ at $E=0$, as shown in \Cref{sec:s-sharp} below.
    
    Under the assumptions of \Cref{thm:1}, the decay of
    $O'$ and the fact that $O(x)\to0$ as $|x|\to\infty$
    imply
    $|O(x)|\lesssim\braket{x}^{-(3/2+\delta)}$.
    The derivative-free estimate above therefore also
    yields the $O(\ep^2)$ rate in the free case.
\end{remark}

\begin{remark}
\label{rem:Lorentzian}
    For fixed $\eta>0$, the Lorentzian
    \[
        L_\eta(x)=\frac1\pi\frac{\eta}{\eta^2+x^2}
    \]
satisfies $|L_\eta(x)|\leq C_\eta\braket{x}^{-2}$ and
$|L_\eta'(x)|\leq C_\eta\braket{x}^{-3}$,
where $C_\eta>0$ depends on $\eta$.

    Hence \Cref{thm:1} applies to $O=L_\eta$. %giving
    %\[\|\mathcal O_\ep-\mathcal O\|_{L^\infty(K)}\leq C_{K,\eta}\ep^2.\]
    %More quantitatively, for $0<\eta\leq1$ we have
    We show in \Cref{sec:Lorentzian} that, for $0<\eta\leq1$,
    \[
        \|\mathcal O_\ep-\mathcal O\|_{L^\infty(K)}
        \leq C_{K,\lambda}\eta^{-2}\ep^2
    \]
    for $\ep^{-1} = N \geq N_0$ where $N_0$ is independent of $\eta$. Moreover, for the free Laplacian ($\lambda=0$), the stronger
    uniform estimate
    \[
        \sup_{0<\eta\leq1}
        \|\mathcal O_\ep-\mathcal O\|_{L^\infty(K)}
        \leq C_K\ep^2
    \]
    holds. 
\end{remark}

\section{Numerics}
\label{sec:numerics}

We conduct four numerical experiments:
\begin{enumerate}
    \item For the free Laplacian, we compare the computed errors
with the asymptotic formulas in \Cref{rem:laplacian},
including the second-order coefficient at $s=2$ and the
logarithmic correction at $s=3/2$.

\item For the Mathieu operator with $\lambda=8$, we examine
the second-order convergence in \Cref{thm:1} and the
distribution of errors across the energy spectrum.

\item We study the effects of kernel decay and regularity,
comparing the observed rates with \eqref{eq:decay-rates}
and testing $C^1$, Lipschitz, and discontinuous kernels.

\item We examine the dependence on the Lorentzian width
$\eta$, comparing the observed error coefficients with
the theoretical $\eta^{-2}$ upper bound, both near
spectral band edges and in the band interior.
\end{enumerate}

\subsection{Setup}
We compute the observables through integrals of the Bloch fibers $H_{\mathrm{d},\ep}(\xi)$, $H_{\mathrm{c}}(\xi)$ of $H_{\rm d, \ep}$, $H_{\rm c}$ over $\xi \in \Gamma^\star = [-\pi,\pi)$. The diagonal of $H_{\mathrm{d},\ep}(\xi)$ is given by
\begin{align}
    E_\ep(q_n) 
    = \frac{2 - 2\cos(\ep q_n)}{\ep^2}
    = \frac4{\ep^2} \sin^2 \frac{\ep q_n}{2} 
\end{align}
for $q_n := \xi + 2\pi n$; 
see \Cref{sec:Bloch} for the details. 

By symmetry under $\xi\mapsto-\xi$, we may approximate these integrals by $Q$-point midpoint quadrature on $[0,\pi]$, with
$\xi_\ell=(\ell-\tfrac12)\pi/Q$:
\begin{align*}
    \mathcal O_\ep(E)
    &\approx \frac1Q\sum_{\ell=1}^{Q}
       \sum_{j=1}^{N}
       O\bigl(E-\ep_j(H_{\rm d,\ep}(\xi_\ell))\bigr),\\
    \mathcal O(E)
    &\approx \frac1Q\sum_{\ell=1}^{Q}
       \sum_{j=1}^{2M+1}
       O\bigl(E-\ep_j(H_{{\rm c},M}(\xi_\ell))\bigr)
       +\mathcal T_M(E).
\end{align*}
Here $N=\ep^{-1}$ and $H_{{\rm c},M}(\xi)$ is the
restriction of $H_{\rm c}(\xi)$ to Fourier indices
$-M,\ldots,M$. In our implementation, we evaluate the discrete dispersion using $E_\ep(q)=4N^2\sin^2(q/(2N))$ to avoid cancellation at small $q/N$.
For power-law and Lorentzian kernels, we compute the %use the
free-particle tail correction
\[
    \mathcal T_M(E)
    =\frac1\pi\int_{(2M+1)\pi}^{\infty}
       O(E-q^2)\,\mathrm dq
\]
explicitly to reduce truncation error in the continuum quantity.

Unless stated otherwise, we take $\lambda=8$, $M=128$,
$Q=1536$, and sample $K=[-8,50]$ on
\[
    K_h:=\{-8+k/10:\ k=0,\ldots,580\}.
\]
The continuum Mathieu band edges in $K$ are approximately
$-3.039$, $1.138$, $16.975$, $38.940$, and $41.975$.

\subsection{Analytic calibration (free Laplacian)}

\begin{figure}[htbp]
    \centering
    \includegraphics[width=0.95\textwidth]{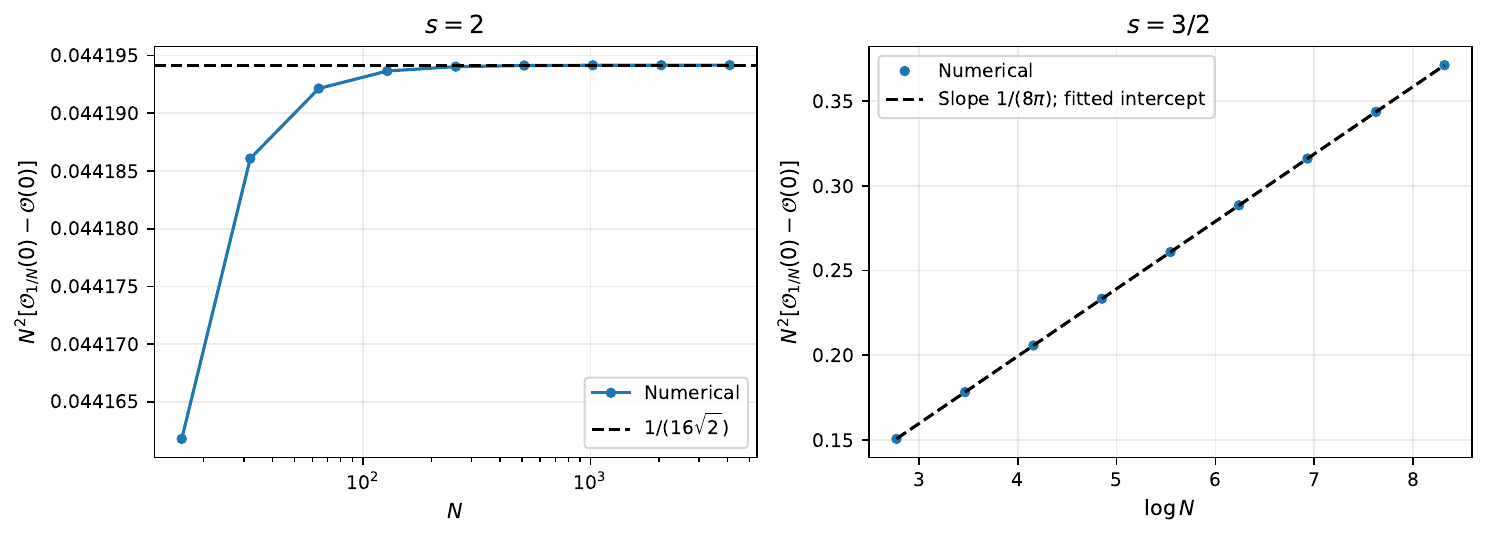}
    \caption{Free Laplacian ($\lambda=0$, $E=0$).
    Left: $N^2[\mathcal O_{1/N}(0)-\mathcal O(0)]$
    converges to $1/(16\sqrt2)$ for $s=2$.
    Right: for $s=3/2$, the same quantity grows
    linearly in $\log N$ with slope $1/(8\pi)$.}
    \label{fig:numerics-free}
\end{figure}

For $\lambda=0$, $E=0$, and
$O_s(x)=\braket{x}^{-s}$, the error is computed directly
from the free dispersion relations:
\begin{align}
    \mathcal O_\ep(0)-\mathcal O(0)
    &=\frac1\pi\int_0^{\pi/\ep}
       \bigl[O_s(-E_\ep(q))-O_s(-q^2)\bigr]
       \,\mathrm dq
    %
    %\\&\quad
    -\frac1\pi\int_{\pi/\ep}^{\infty}
       O_s(-q^2)\,\mathrm dq.
    \label{eq:Laplacian-E=0}
\end{align}
In Figure~\ref{fig:numerics-free} we plot errors \cref{eq:Laplacian-E=0} relative to $\ep^2$ for both $s = 2$ and $s = \frac32$.
We use $N\in\{2^n : n=4,\dots,12\}$.
For $s=2$, the scaled error at $N=4096$ is
$0.044194173$, agreeing with the exact coefficient
$1/(16\sqrt2)\simeq0.044194174$ proved in
\eqref{eq:laplacian-second-order-sharp}, below.
For $s=3/2$, a linear fit of the scaled error against
$\log N$ for $N\geq128$ gives slope $0.039788807$,
compared with $1/(8\pi)\simeq0.039788736$ proved in
\eqref{eq:laplacian-critical-example}, below.

\subsection{Mathieu spectral profile and band-edge localization}

\begin{figure}[htbp]
    \centering
    \includegraphics[width=0.89\textwidth]{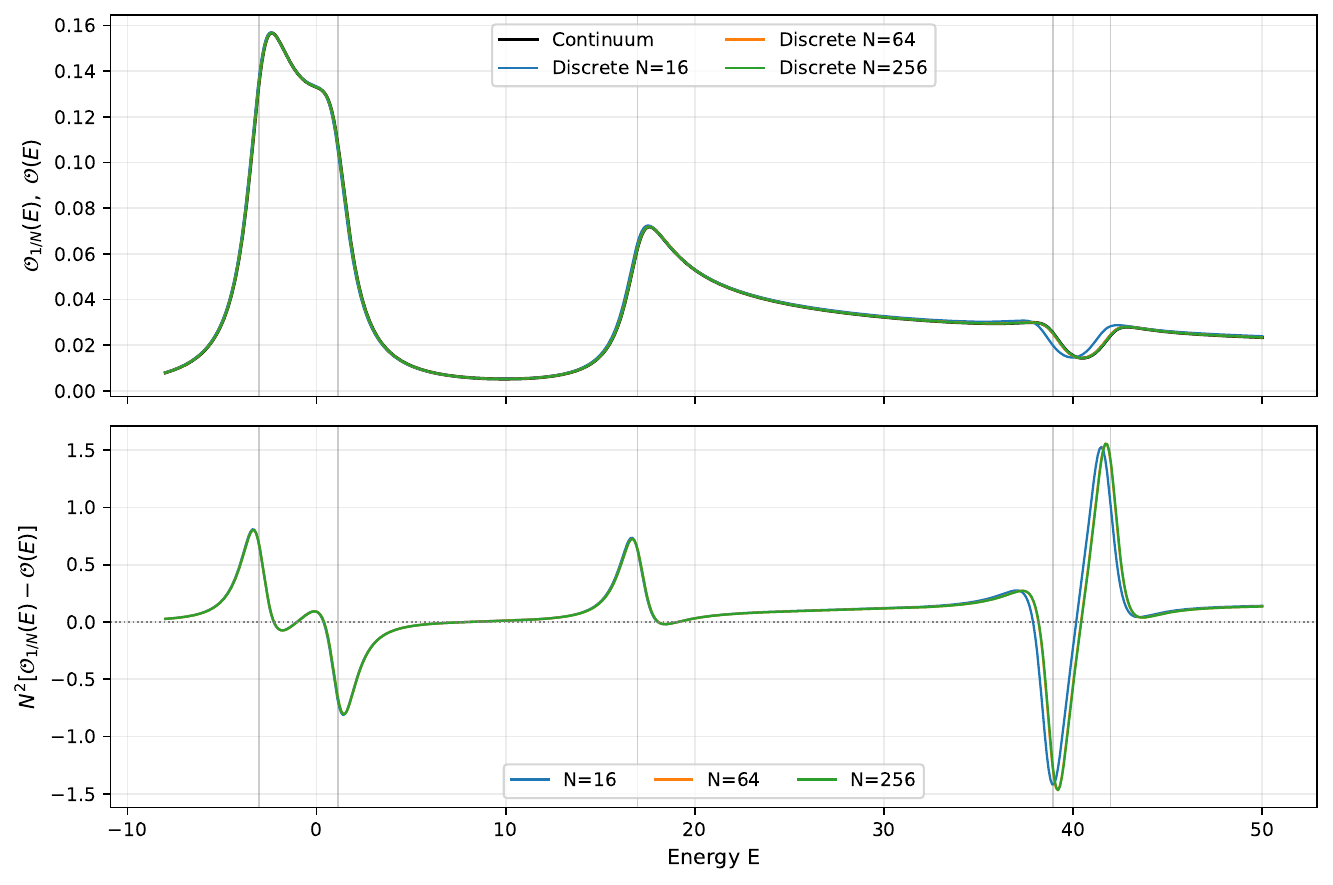}
    \caption{Mathieu operator with $\lambda=8$ and $O=L_1$.
    Top: continuum and discrete observables for
    $N=16,64,256$. Bottom: signed errors multiplied
    by $N^2$. Vertical lines mark the continuum
    band edges in $[-8,50]$.}
    \label{fig:numerics-mathieu}
\end{figure}

Figure~\ref{fig:numerics-mathieu} shows the discrete
and continuum observables for $\lambda=8$,
$L_1(x)=1/[\pi(1+x^2)]$, and $N=16,64,256$,
together with the scaled errors
$N^2[\mathcal O_{1/N}(E)-\mathcal O(E)]$.
The profiles for $N=64$ and $256$ nearly coincide,
with the largest errors near spectral band edges.
This motivates the width-dependence study in
\S\ref{subsec:eta-scaling}.

\subsection{Decay and regularity of observables}

For $N\in\{16,32,64,128,256,512\}$, we compute
the sampled maximum errors and empirical orders of convergence
\[
    e_N:=\max_{E\in K_h}
    |\mathcal O_{1/N}(E)-\mathcal O(E)|,
    \qquad
    p_N:=\log_2\frac{e_N}{e_{2N}}.
\]

\smallskip
\noindent\textbf{Decay exponent.}
We test $O_s(x)=\braket{x}^{-s}$ for
$s\in\{0.75,1,1.25,1.5,2\}$.
At the two ends, $s=0.75$ and $s=2$ cleanly match the rates in
\eqref{eq:decay-rates}, reaching $p_{256}=0.501$ and $p_{256}=2.000$,
respectively. For $s=1.25$, the empirical order decreases from
$1.934$ to $1.840$, trending toward $\ep^{3/2}$. By contrast,
$s=1$ exhibits second-order convergence ($p_{256}=2.000$), faster
than the general bound. 
%\jtc{is it possible that the leading order is $c_s r_s(\ep)$ and $c_s \to 0$ as $s \to 1$? You compute $c_{s}$ for $s \geq \frac32$ - maybe we could eventually compute $c_s$ for $s \in (1/2,3/2)$ to show that the results are sharp and $c_1 = 0$ (if this is true) - we can put on arxiv without this...}
At $s=3/2$, the sampled maximum gives
$p_{256}=1.991$. Fixed-energy calculations at
$E=0,8$, extended to $N=1024$ with $M=256$
and $Q=256$, give logarithmic slopes $0.039876$
and $0.039771$, close to the free coefficient
$1/(8\pi)\simeq0.039789$.

\smallskip
\noindent\textbf{Kernel regularity.}
We compare $L_1$ with three kernels supported
on $[-4,4]$, each normalized to unit integral:
\[
\begin{aligned}
    O_{\rm cpt}(x)
    &=\frac{15}{64}
      \left(1-\frac{x^2}{16}\right)_+^2,\\
    O_{\rm hat}(x)
    &=\frac14\left(1-\frac{|x|}{4}\right)_+,\\
    O_{\rm box}(x)
    &=\frac18\bm 1_{[-4,4]}(x).
\end{aligned}
\]
These are $C^1\setminus C^2$, Lipschitz, and
discontinuous kernels, respectively.
For $O_{\rm box}$, we compute
$\mathcal O_{\rm box}(E)=\rho([E-4,E+4])/8$
from the integrated density of states using
monotone band-crossing root finding
($Q_{\rm box}=1025$). Its maximum error is
evaluated on an augmented grid
$K_{h,N}^{\rm box}$ containing samples near
the shifted band edges.

Both $O_{\rm cpt}$ and $O_{\rm hat}$ exhibit
second-order convergence ($p_{256}=2.000$),
as does $L_1$. The result for $O_{\rm hat}$ is consistent with the extension of the argument in
\Cref{sec:main-proof} to locally absolutely continuous
kernels satisfying the same decay bounds. 
For $O_{\rm box}$, the observed convergence is
first-order ($p_{256}=0.996$). The largest errors
occur near $E\approx-3.039\pm4$, consistent with
the square-root behavior of the integrated
density of states under an $O(\ep^2)$
band-edge displacement.

\begin{figure}[htbp]
    \centering
    \includegraphics[width=0.98\textwidth]{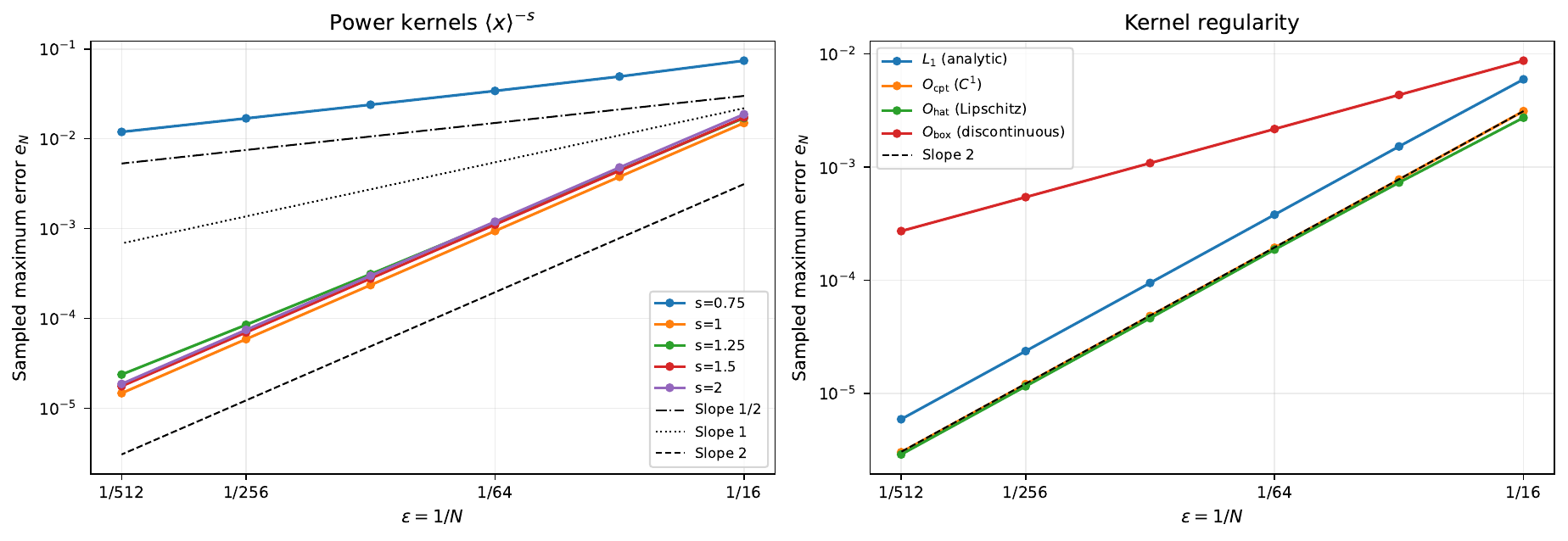}
    \caption{Mathieu operator ($\lambda=8$):
    sampled maximum errors versus $\ep=1/N$.
    Left: power kernels with
    $s\in\{0.75, 1,1.25,1.5,2\}$.
    Right: $L_1$, $O_{\rm cpt}$, $O_{\rm hat}$,
    and $O_{\rm box}$; the box errors use
    band-edge-aligned energy samples.
    Reference lines have slopes $1/2$, $1$, and $2$
    (left), and $2$ (right).}
    \label{fig:numerics-sharpness}
\end{figure}
\begin{figure}[htbp]
    \centering
    \includegraphics[width=0.78\textwidth]{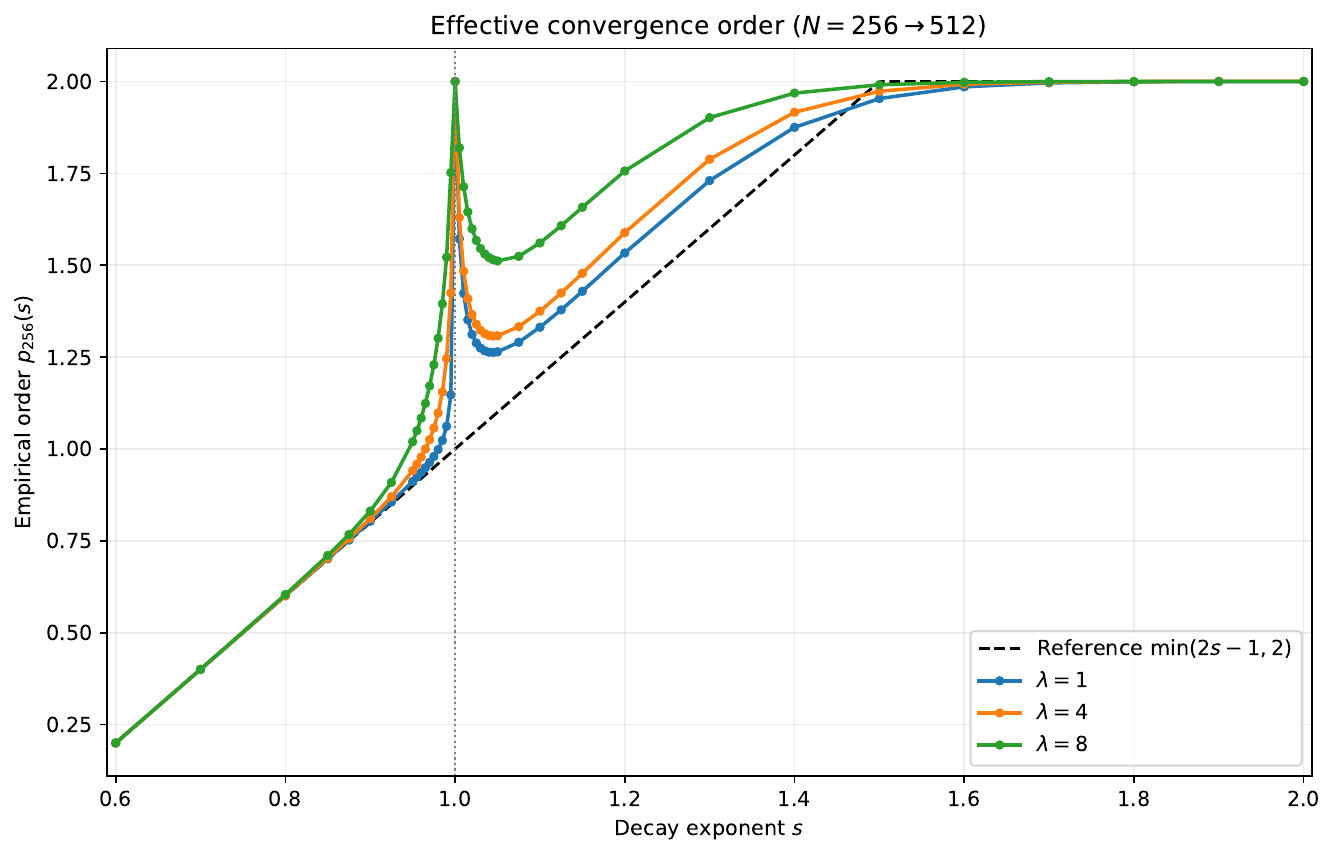}
    \caption{Empirical convergence order $p_{256}(s)$ for
    $O_s(x)=\braket{x}^{-s}$ with $\lambda\in\{1,4,8\}$ across
    $s\in[0.6,2]$ (refined near $s=1$). The dashed line marks
    the reference exponent $\min(2s-1,2)$ from \eqref{eq:decay-rates}.}
    \label{fig:numerics-decay-sweep}
\end{figure}

\begin{remark}
    Figure~\ref{fig:numerics-sharpness} shows
    unexpectedly fast second-order convergence at $s=1$, motivating
    the finer sweep in Figure~\ref{fig:numerics-decay-sweep}, which
    tracks $p_{256}(s)$ across $s\in[0.6,2]$ for
    $\lambda\in\{1,4,8\}$.
    For $s<1$ away from the peak, the curves closely follow the reference exponent
    $2s-1$, whereas at $s=1$ all three peak sharply at
    $p_{256}(1)\approx2$. 
    For $1<s<3/2$, the observed orders lie above $2s-1$
    at the sampled values, with larger deviations for larger
    $\lambda$. This may reflect finite-$N$ competition between
    second-order low-energy errors and contributions of order
    $\ep^{2s-1}$.
    The peak at $s=1$ may reflect a cancellation of the leading
    $\ep^{2s-1}$ term, probably leaving an
    $O(\ep^2)$ remainder; a quantitative asymptotic analysis for $s\in(\frac12,\frac32)$ is left for future work.
\end{remark}

\begin{remark}
    The right panel of Figure~\ref{fig:numerics-sharpness}
    shows second-order convergence for the $C^1$ and
    Lipschitz kernels, but first-order convergence for
    the discontinuous box kernel. For compactly supported
    Lipschitz kernels, the second-order rate follows from
    the eigenvalue comparison \eqref{eq:pf-low-eigenvalue-comparison} (below) and the uniform
    spectral growth bound, and the extension of the
    derivative estimate discussed in the proof of
    \Cref{sec:main-proof}. For the box kernel, convergence
    reduces to estimating the DOS measures with singularities, whose estimate remains for future work.
\end{remark}
\subsection{Dependence on the Lorentzian width}
\label{subsec:eta-scaling}

Remark~\ref{rem:Lorentzian} gives an
$O(\eta^{-2}\ep^2)$ upper bound for
$0<\eta\leq1$. We examine the observed
$\eta$-dependence for $\lambda=8$, using
$\eta\in\{1,2^{-1},\ldots,2^{-5}\}$,
$Q=\max(1536,\lceil128/\eta\rceil)$,
and energy grids refined near the band edges.

Writing
$D_{N,\eta}(E):=\mathcal O_{1/N,\eta}(E)
-\mathcal O_\eta(E)$, we measure
\begin{align*}
    C_N^{\max}(\eta)
    &:=N^2\max_E|D_{N,\eta}(E)|,\\
    C_N^{\rm edge}(\eta)
    &:=N^2D_{N,\eta}(E_{\rm edge}),\\
    C_N^{\rm int}(\eta)
    &:=N^2D_{N,\eta}(25),
\end{align*}
where the maximum is over the refined grid
and $E_{\rm edge}\approx16.9754$.
Doubling $N$ gives agreement within $1.5\%$
for all six widths, with final differences
below $0.87\%$ at $N=256$ or $512$.

The scaled band-edge shift
$a_N=N^2(E_{{\rm edge},1/N}-E_{\rm edge})$
approaches $-16.207$.
The interior coefficient varies little,
from $0.09265$ at $\eta=1$ to $0.09216$
at $\eta=1/32$. By contrast, fits over
the four smallest widths give
\[
    C_N^{\max}(\eta)\propto\eta^{-1.478},
    \qquad
    |C_N^{\rm edge}(\eta)|
    \propto\eta^{-1.470}.
\]
The exponents are close to $-3/2$, as
suggested by the inverse-square-root
DOS singularity and the $O(\ep^2)$
band-edge shift. This remains a numerical
observation rather than a proved asymptotic
law as $\eta\downarrow0$.

\begin{figure}[htbp]
    \centering
    \includegraphics[width=0.68\textwidth]{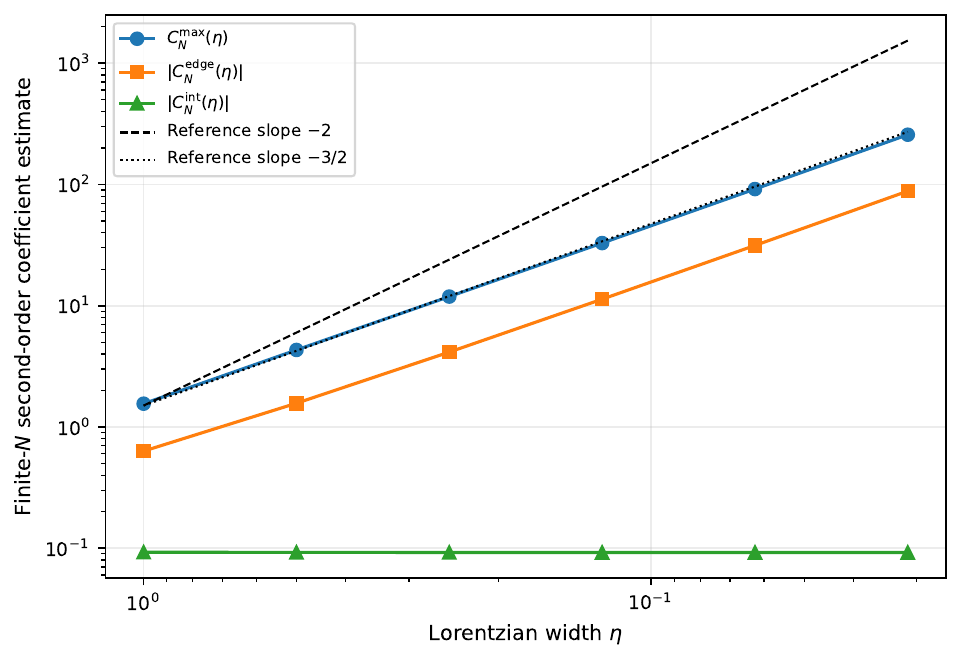}
    \caption{Mathieu operator ($\lambda=8$):
    finite-$N$ second-order error coefficients
    versus Lorentzian width $\eta$, ordered
    from larger to smaller widths.
    All widths passed the refinement check.
    Reference slopes are $-2$ (theoretical
    bound) and $-3/2$ (band-edge hypothesis).}
    \label{fig:numerics-eta}
    %\jtc{we can use $C_N^{\rm max}$ etc in the legend}
\end{figure}
\begin{remark}
    Figure~\ref{fig:numerics-eta} suggests that the
    general $\eta^{-2}$ bound in Remark~\ref{rem:Lorentzian} is not sharp.
    The observed $\eta^{-3/2}$ scaling near band
    edges motivates sharper width-dependent estimates,
    which we leave for future work.
\end{remark}
\subsection{Convergence diagnostics}

Selected refinement tests show small numerical
changes relative to the measured errors.
Increasing $M$ from $128$ to $256$, with the
free-particle tail correction, changes the
$s=1$ reference by at most $1.90\times10^{-12}$.
Increasing $Q$ from $1536$ to $3072$ changes
the $O_{\rm hat}$ observable at $N=128$ by at
most $6.24\times10^{-8}$. Refining the box
band-crossing grid from $1025$ to $2049$
changes $O_{\rm box}$ by at most
$1.92\times10^{-7}$.

\FloatBarrier

\section{Conclusions}

We establish uniform second-order discrete-to-continuum
convergence for a class of density-of-states observables of
the one-dimensional Mathieu operator. The proof combines
low-energy Bloch-fiber eigenvalue comparisons with
high-energy tail estimates. For the free Laplacian,
explicit DOS densities give derivative-free convergence
bounds, including a sharp $\ep^2\log(1/\ep)$ rate at the
critical decay exponent $s=3/2$ and a nonzero second-order
coefficient for $s>3/2$.

Numerical experiments show second-order convergence for
the Mathieu operator with smooth and Lipschitz kernels,
while the discontinuous box kernel exhibits first-order
convergence near band edges. For Lorentzian kernels, the
fitted dependence of the band-edge error coefficients on
the width $\eta$ is close to $\eta^{-3/2}$ over the tested
range, compared with the general $\eta^{-2}$ upper bound.
This points to sharper width-dependent estimates near
spectral band edges.

\section{Proofs}
\label{sec:proofs}

\subsection{Preliminaries}

Throughout the proofs, $C$ denotes a positive constant that may
change from one line to the next. Unless otherwise stated, constants
may depend on the fixed parameter $\lambda$, on the decay bounds for
$O$, and on the compact set $K$, but are independent of $\ep$,
$N$, $j$, $\xi$, and of the variable $x$. For $a\leq b$, we will write $[b,a] := [a,b]$.

\subsubsection{Elementary bounds}

We will use: for $x \in \mathbb R$, we have
\begin{align}
    0 \leq x^2 - 2(1-\cos x)
    = \frac1{12} \cos(\theta_x) x^4
    \leq \frac{x^4}{12}
\end{align}
for some $\theta_x \in [0,x]$. The first inequality
follows from $|2\sin(x/2)|\leq|x|$, and the equality follows
from Taylor's theorem. In particular,
\[
    0\leq q^2-E_\ep(q)\leq\frac{\ep^2q^4}{12}
\]
for $E_\ep(q):=\frac{2-2\cos(\ep q)}{\ep^2}$.

\subsubsection{Fourier and Bloch transforms}
\label{sec:Bloch}

Let $N:=\ep^{-1}\in\mathbb N$ and $\Gamma^\star:=[-\pi,\pi)$.
We take
\[
    I_N:=\{-\lfloor N/2\rfloor,\ldots,\lceil N/2\rceil-1\},
    \qquad |I_N|=N,
\]
and write $n_-:=\min I_N$, $n_+:=\max I_N$ when referring to
its endpoints. For fixed $\xi\in\Gamma^\star$, we let $q_n:=\xi+2\pi n$.
For functions of finite support in unit cells, the Bloch transforms
may be written as
\[
    (\mathcal B_{\rm c}u)(\xi,x)
      :=\sum_{k\in\Z}e^{-ik\xi}u(x+k),
    \qquad x\in[0,1),
\]
and
\[
    (\mathcal B_{\rm d}u)(\xi)_r
      :=\sum_{k\in\Z}e^{-ik\xi}u(\ep(r+kN)),
    \qquad r=0,\ldots,N-1.
\]
By Parseval's identity, these extend to unitary maps onto the
direct integrals of the corresponding cell spaces with measure
$\mathrm d\xi/(2\pi)$.
The continuum fiber satisfies the Bloch condition
$u(x+1)=e^{i\xi}u(x)$. Writing
$u(x)=\sum_{n\in\Z}c_ne^{iq_nx}$ gives the continuum
fiber on $\ell^2(\Z)$:
\begin{align}
    (H_{\rm c}(\xi)c)_n
    &=q_n^2c_n+\lambda(c_{n-1}+c_{n+1}),
    \qquad n\in\Z.\label{eq:continuum-bloch}
\end{align}
The discrete lattice has $N$ sites per period, with Bloch
condition $u_{\ell+N}=e^{i\xi}u_\ell$. On one cell its Fourier
expansion is
\[
    u_{\ell}=\frac1{\sqrt N}
         \sum_{n\in I_N}c_ne^{iq_n\ep\ell},
    \qquad \ell=0,\ldots,N-1.
\]
Modes with indices differing by $N$ agree at lattice sites.
Consequently, the discrete fiber is the $N\times N$ Hermitian matrix
\begin{align}
    (H_{\rm d,\ep}(\xi)c)_n
    &=E_\ep(q_n)c_n+\lambda(c_{n-1}+c_{n+1}),
    \qquad n\in I_N,\label{eq:discrete-bloch}
\end{align}
where the indices on the right-hand side are taken cyclically
modulo $N$. In particular, the potential couples the two endpoints
$n_-$ and $n_+$ in the discrete fiber; there are no cyclic corner
couplings in the continuum fiber. Write $H_N^{\rm per}(\xi)$
for the matrix obtained from $H_{\rm d,\ep}(\xi)$ by replacing
$E_\ep(q_n)$ by $q_n^2$, and $H_N(\xi)$ for the same matrix
with the cyclic corner couplings removed. We only use these
matrix formulas for sufficiently large $N$.

The Bloch decomposition also gives the trace formula associated
with the unit cell $[0,1)$. For bounded nonnegative Borel functions $f$
(and for complex-valued $f$ whenever the corresponding traces
converge absolutely),
\begin{align}
    \Tr\big(\chi_{[0,1)}f(H_{\rm d,\ep})\chi_{[0,1)}\big)
    &=\int_{\Gamma^\star}\Tr f(H_{\rm d,\ep}(\xi))
      \frac{\mathrm d\xi}{2\pi},\label{eq:discrete-bloch-trace}\\
    \Tr\big(\chi_{[0,1)}f(H_{\rm c})\chi_{[0,1)}\big)
    &=\int_{\Gamma^\star}\Tr f(H_{\rm c}(\xi))
      \frac{\mathrm d\xi}{2\pi}.\label{eq:continuum-bloch-trace}
\end{align}
Indeed, under the Bloch transform an orthonormal basis supported
in a single unit cell is identified with the same basis in each
fiber. Summing the corresponding diagonal matrix elements and
integrating over $\xi$ gives the trace identities. In the discrete
case $[0,1)\cap\ep\Z$ contains exactly $N$ sites, so no additional
factor of $\ep$ appears in \eqref{eq:discrete-bloch-trace}.
Taking $f=\bm1_A$ recovers the density-of-states measures defined
above. Under the decay assumptions of \Cref{thm:1}, the eigenvalue
bounds below justify the same identities with $f(t)=O(E-t)$.

For later use, uniformly for $n\in I_N$, $\xi\in\Gamma^\star$,
and $N\geq2$,
\begin{align}
    |\ep q_n|\leq\pi\bigl(1+N^{-1}\bigr)\leq\frac{3\pi}{2},
    \qquad
    \frac{8}{9\pi^2}q_n^2\leq E_\ep(q_n)\leq q_n^2.
\label{eq:epq-Eq}
\end{align}
The lower bound follows from the monotonicity of
$2(1-\cos t)/t^2$ for $0<t<2\pi$.

\subsubsection{Eigenvalue comparison}

Suppose that $A$ is self-adjoint, bounded below, and has compact
resolvent. Its min--max values are
\begin{align}
    \ep_j(A):=\inf_{\substack{V_j\subset Q(A)\\\dim V_j=j}}
    \sup_{\substack{v\in V_j\\\|v\|=1}}\big(v,Av\big),
\end{align}
where the expression $\big(v,Av\big)$ is understood as the
quadratic form of $A$ on its form domain $Q(A)$. The values
$\ep_j(A)$ are its eigenvalues, repeated with multiplicity.
Write $A\leq B$ if the corresponding quadratic forms are
ordered on their common form domain.

\begin{lemma}\label{lem:bracketing}
    Suppose that $L$ is self-adjoint, bounded below, and has
    compact resolvent. Let $\psi_1,\psi_2,\dots$ be an orthonormal
    basis of eigenvectors of $L$, with
    $L\psi_j=\ep_j(L)\psi_j$, and define
    $V_j:=\mathrm{span}\{\psi_i\}_{i=1}^j$.
    Let $A_1,A_2,U$ be self-adjoint operators on the same Hilbert
    space, with the same quadratic-form domain as $L$, and assume
    \[
        L\leq A_1,A_2\leq U,\qquad
        U-L\ \text{is bounded and nonnegative}.
    \]
    Then $A_1,A_2,U$ have compact resolvents, and
    \begin{align}
        \ep_j(L)\leq\ep_j(A_1),\ep_j(A_2)
        \leq\ep_j(L)
        +\max_{\substack{v\in V_j\\\|v\|=1}}
            \big(v,(U-L)v\big).
    \end{align}
    In particular,
    \[
        |\ep_j(A_1)-\ep_j(A_2)|
        \leq\max_{\substack{v\in V_j\\\|v\|=1}}
          \big(v,(U-L)v\big)
        \leq\|U-L\|.
    \]
    If $L\geq-\gamma$, then
    $\|Lv\|\leq|\ep_j(L)|+\gamma$ for
    $v\in V_j$ with $\|v\|=1$.
\end{lemma}

\begin{remark}
    The bound $|\ep_j(A_1)-\ep_j(A_2)|\leq\|U-L\|$
    alone is not sufficient for the boundary-coupling estimates
    below; we use the quadratic form on $V_j$.
\end{remark}

\begin{proof}
    Since $U-L$ is bounded and the operators have the same form
    domain, their form norms are equivalent. Compactness of the
    corresponding form-domain embedding therefore implies that
    $A_1,A_2,U$ have compact resolvents.
    By the min--max principle,
    $\ep_j(L)\leq\ep_j(A_k)$, $k=1,2$, while
    \begin{align*}
        \ep_j(A_k)
        &\leq\max_{\substack{v\in V_j\\\|v\|=1}}
          \big(v,A_kv\big)\\
        &\leq\ep_j(L)+
          \max_{\substack{v\in V_j\\\|v\|=1}}
          \big(v,(U-L)v\big).
    \end{align*}
    This proves the eigenvalue estimates. The last assertion
    follows by expanding $v$ in the first $j$ eigenvectors of $L$
    and using $-\gamma\leq\ep_i(L)\leq\ep_j(L)$.
\end{proof}

\subsection[Proof of the main theorem]{Proof of \texorpdfstring{\Cref{thm:1}}{the main theorem}}\label{sec:main-proof}
Notice that, by the Bloch decomposition and the trace formula for the
density of states, we may write
\begin{align*}
    \mathcal O(E)
    &= \int_{\Gamma^\star}
    \sum_{j\geq 1}
    O\big(E-\ep_j(H_{\rm c}(\xi))\big)
    \frac{\mathrm d\xi}{2\pi},\\
    \mathcal O_\ep(E)
    &= \int_{\Gamma^\star}
    \sum_{j=1}^{N}
    O\big(E-\ep_j(H_{\rm d,\ep}(\xi))\big)
    \frac{\mathrm d\xi}{2\pi},
\end{align*}
where $\Gamma^\star=[-\pi,\pi)$ and $N=\ep^{-1}\in\mathbb N$.
The absolute convergence of these sums follows from the spectral
bounds given below. Let $j_0:=\lfloor N/4\rfloor$. Then
\begin{align}
    \big|\mathcal O(E)-\mathcal O_\ep(E)\big|
    &\leq \int_{\Gamma^\star}\Bigg[
        \sum_{j\leq j_0}
        \Big|
            O\big(E-\ep_j(H_{\rm c}(\xi))\big)
            -O\big(E-\ep_j(H_{\rm d,\ep}(\xi))\big)
        \Big| \nonumber\\
    &\hspace{1.65cm}+
        \sum_{j_0<j\leq N}
        \Big|O\big(E-\ep_j(H_{\rm d,\ep}(\xi))\big)\Big|
        +\sum_{j>j_0}
        \Big|O\big(E-\ep_j(H_{\rm c}(\xi))\big)\Big|
    \Bigg]\frac{\mathrm d\xi}{2\pi}.
    \label{pf-1}
\end{align}

For the remainder of the proof, we fix $\xi\in\Gamma^\star$,
write $q_n:=\xi+2\pi n$ for $n\in\mathbb Z$, and consider
$H_{\rm d,\ep}:=H_{\rm d,\ep}(\xi)$ and
$H_{\rm c}:=H_{\rm c}(\xi)$.

First, there exist $C_1,C_2>0$, independent of $N$,
$j$, and $\xi$, such that
\begin{align}
    \ep_j(H_{\rm c}(\xi)) &\geq C_1j^2-C_2,
    &&j\geq1, \nonumber\\
    \ep_j(H_{\rm d,\ep}(\xi)) &\geq C_1j^2-C_2,
    &&1\leq j\leq N.
    \label{eq:pf-spectral-growth}
\end{align}
Indeed, the frequencies $q_n=\xi+2\pi n$ are spaced
by $2\pi$, so at most $j-1$ of them can satisfy
$|q_n|<\pi(j-1)$. Consequently,
\[
    \ep_j\bigl(\operatorname{diag}_{n\in\Z}(q_n^2)\bigr)
    \geq \pi^2(j-1)^2.
\]
The same bound holds for the restriction to $I_N$,
since removing diagonal entries cannot decrease
the $j$-th smallest eigenvalue.

Using \cref{eq:epq-Eq} and the fact that the potential
matrices have norm at most $2|\lambda|$, the min--max
principle gives
%\jtc{if we need these again, we can reference %\cref{eq:epq-Eq}
%}Moreover, for $n\in I_N$ and $N\geq2$,
%$|\ep q_n|\leq3\pi/2$, and hence
%\[
    %\frac{8}{9\pi^2}q_n^2
    %\leq E_\ep(q_n)\leq q_n^2.
%\]
%Since the potential matrices have norm at most
%$2|\lambda|$, the min--max principle gives
\[
\begin{aligned}
    \ep_j(H_{\rm c}(\xi))
    &\geq \pi^2(j-1)^2-2|\lambda|,\\
    \ep_j(H_{\rm d,\ep}(\xi))
    &\geq \frac89(j-1)^2-2|\lambda|.
\end{aligned}
\]
This proves \eqref{eq:pf-spectral-growth}.

For the upper bound, we choose the $j$ Fourier modes
with smallest $|q_n|$. For $1\leq j\leq j_0$
and sufficiently large $N$, these modes belong to
$I_N$ and satisfy $|q_n|\leq\pi(j+1)$.
Using $E_\ep(q_n)\leq q_n^2$ and the min--max
principle, we obtain
\[
    \ep_j(H_{\rm d,\ep}(\xi))
    , \ep_j(H_{\rm c}(\xi)), \ep_j(H_{N}(\xi))
    \leq \pi^2(j+1)^2+2|\lambda|,
    \qquad 1\leq j\leq j_0,
\]
uniformly in $\xi$.

Fix a compact set $K\subset\R$. By
\eqref{eq:pf-spectral-growth} and
$|O(x)|\lesssim\braket{x}^{-3/2}$, for $E\in K$,
\begin{align*}
    &\sum_{j_0<j\leq N}
    \Big|O\big(E-\ep_j(H_{\rm d,\ep}(\xi))\big)\Big|
    +\sum_{j>j_0}
    \Big|O\big(E-\ep_j(H_{\rm c}(\xi))\big)\Big|\\
    &\qquad\leq C_K\sum_{j>j_0}(j+1)^{-3}
    \leq C_K(j_0+1)^{-2}
    \leq C_K\ep^2.
\end{align*}
The constants are uniform in $\xi$.

For the first sum in \cref{pf-1}, since $O\in C^1(\R;\C)$,
the fundamental theorem of calculus gives, for any
real $a,b$,
\begin{equation}
    |O(E-a)-O(E-b)|
    \leq |a-b|
    \sup_{z\in[a,b]}
    |O'(E-z)|.
    \label{eq:pf-derivative-estimate}
\end{equation}
%\jtc{I dont think we need this (``This inequality also holds for complex-valued $O$.''}
%\jtc{If we wanted to weaken the assumption on $O$ we could just replace $\sup$ with $\rm ess \sup$ (so $O$ only has to be absoulutely continuous $\equiv$ can write $O(x) = O(a) + \int_a^x o(t)\mathrm{d}t$ for some (Leb. integrable) function $o$ - this then applies to the hat function.)}

More generally, the same inequality holds for locally absolutely continuous $O$ satisfying the decay
assumptions of \Cref{thm:1}, with the bound on $O'$
holding almost everywhere. 
For \eqref{eq:pf-derivative-estimate} and the derivative
estimate below,
$\sup$ should be replaced by $\operatorname*{ess\,sup}$. In particular,
the argument also applies to compactly supported Lipschitz kernels such as $O_{\rm hat}$.

By \eqref{eq:pf-spectral-growth}, both
$\ep_j(H_{\rm c}(\xi))$ and
$\ep_j(H_{\rm d,\ep}(\xi))$ are bounded below
by $C_1j^2-C_2$. Hence, for $E\in K$ and
every $z$ between these eigenvalues,
\[
    \braket{E-z}\geq c_K(j+1)^2.
\]
For bounded $j$, the estimate follows from
$\braket{E-z}\geq1$ after decreasing $c_K$.
The derivative assumption in \Cref{thm:1}
therefore implies
\[
    \sup_{z\in[
        \ep_j(H_{\rm c}(\xi)), 
        \ep_j(H_{\rm d,\ep}(\xi))
    ]}
    |O'(E-z)|
    \leq C_K(j+1)^{-5-2\delta}.
\]

It remains to establish the following eigenvalue
comparison for $j\leq j_0$:
\begin{equation}
    \big|\ep_j(H_{\rm c}(\xi))
         -\ep_j(H_{\rm d,\ep}(\xi))\big|
    \leq C\big(\ep^2(j+1)^4+j\ep^4\big),
    \label{eq:pf-low-eigenvalue-comparison}
\end{equation}
%\jtc{clearer to put $\ep^4$ instead of $N^{-4}$?}
uniformly in $\xi$. We prove this through a chain
of approximations, applying
Lemma~\ref{lem:bracketing} at each step.

\begin{enumerate}
\item Compare the periodic matrix $H_{\rm d, \ep}$ with $H_N^{\rm per}$, the same matrix but with diagonal entries $E_\ep(q_n)$ replaced with $q_n^2$. The error obtained here is $O( \ep^2 j^4 )$,

\item Take $H_N^{\rm per}$ and remove corners to obtain $H_N$. The elementary boundary estimate gives an error of $O(jN^{-4})$,

\item Embed $H_N$ into $H_- \oplus H_N \oplus H_+$; we have $\sigma(H_- \oplus H_N \oplus H_+) = \sigma(H_-) \cup \sigma(H_N) \cup \sigma(H_+)$ and we have $\ep_j( H_{\pm} ) \geq C_1 (j+N)^2 - C_2$,

\item Add the couplings to obtain $H_{\rm c}$. The elementary boundary estimate again gives an error of $O(jN^{-4})$. 
\end{enumerate}

\begin{figure}[htbp]
\centering
\resizebox{\textwidth}{!}{%
\begin{tikzpicture}[
    >=Stealth,
    font=\small,
    rbox/.style={draw=red!80!black, thick, inner sep=1.5pt, minimum width=12pt, minimum height=12pt},
    blk/.style={draw=black, thick},
    steparrow/.style={->, thick, shorten >=3pt, shorten <=3pt}
]

% ===================== TOP ROW =====================
\node (M1) at (0,0) {$
\begin{bmatrix}
E_\ep(q_{n_-}) & \lambda &        &         & \lambda \\
\lambda        & \ddots  & \ddots &         &         \\
               & \ddots  & \ddots & \ddots  &         \\
               &         & \ddots & \ddots  & \lambda \\
\lambda        &         &        & \lambda & E_\ep(q_{n_+})
\end{bmatrix}
$};
\node[below=4pt of M1] {$H_{\rm d,\ep}$};

\node (M2) at (7.1,0) {$
\begin{bmatrix}
q_{n_-}^2 & \lambda &        &         & \tikz[baseline=(c1.base)]\node[rbox](c1){$\lambda$}; \\
\lambda   & \ddots  & \ddots &         &         \\
          & \ddots  & \ddots & \ddots  &         \\
          &         & \ddots & \ddots  & \lambda \\
\tikz[baseline=(c2.base)]\node[rbox](c2){$\lambda$}; & & & \lambda & q_{n_+}^2
\end{bmatrix}
$};
\node[below=4pt of M2] {$H_N^{\rm per}$};

\draw[steparrow] (M1.east) -- node[above=2pt, align=center] {\footnotesize (1)\\[-2pt]\scriptsize replace\\[-2pt]\scriptsize $E_\ep(q_n)$\\[-2pt]\scriptsize by $q_n^2$} (M2.west);

\node (M3) at (13.7,0) {$
\begin{bmatrix}
q_{n_-}^2 & \lambda &        &         & \tikz[baseline=(c3.base)]\node[rbox](c3){\phantom{$\lambda$}}; \\
\lambda   & \ddots  & \ddots &         &         \\
          & \ddots  & \ddots & \ddots  &         \\
          &         & \ddots & \ddots  & \lambda \\
\tikz[baseline=(c4.base)]\node[rbox](c4){\phantom{$\lambda$}}; & & & \lambda & q_{n_+}^2
\end{bmatrix}
$};
\node[below=4pt of M3, align=center] {$H_N$\\[-2pt]\scriptsize (truncation of $H_{\rm c}$)};

\draw[steparrow] (M2.east) -- node[above=2pt, align=center] {\footnotesize (2)\\[-2pt]\scriptsize remove\\[-2pt]\scriptsize corners} (M3.west);

% ===================== BOTTOM ROW =====================
\draw[steparrow] (-2.2,-5.0) -- node[above=2pt, align=center] {\footnotesize (3)\\[-2pt]\scriptsize attach\\[-2pt]\scriptsize blocks $H_\pm$} (-0.4,-5.0);

\begin{scope}[shift={(2.1,-5.0)}]
    \draw[blk] (-2.2, 1.1) -- (-0.9, 1.1) -- (-0.9, 2.3);
    \node at (-1.55, 1.75) {$H_-$};
    \node[scale=0.8] at (-1.28, 1.32) {$q_{n_--1}^2$};

    \draw[blk] (-0.9, 1.1) rectangle (0.9, -0.7);
    \node at (0, 0.2) {$H_N$};
    \node[scale=0.8] at (-0.52, 0.85) {$q_{n_-}^2$};
    \node[scale=0.8] at (0.52, -0.45) {$q_{n_+}^2$};

    \draw[blk] (0.9, -1.9) -- (0.9, -0.7) -- (2.2, -0.7);
    \node at (1.55, -1.35) {$H_+$};
    \node[scale=0.8] at (1.32, -0.92) {$q_{n_++1}^2$};

    \node[rbox, minimum width=9pt, minimum height=9pt] at (-0.70, 1.30) {};
    \node[rbox, minimum width=9pt, minimum height=9pt] at (-1.10, 0.90) {};
    \node[rbox, minimum width=9pt, minimum height=9pt] at (1.10, -0.50) {};
    \node[rbox, minimum width=9pt, minimum height=9pt] at (0.70, -0.90) {};

    \node at (0, -2.55) {$H_- \oplus H_N \oplus H_+$};
\end{scope}

\draw[steparrow] (4.5,-5.0) -- node[above=2pt, align=center] {\footnotesize (4)\\[-2pt]\scriptsize add\\[-2pt]\scriptsize couplings} (6.4,-5.0);

\begin{scope}[shift={(8.9,-5.0)}]
    \draw[blk] (-2.2, 1.1) -- (-0.9, 1.1) -- (-0.9, 2.3);
    \node at (-1.55, 1.7) {$H_-$};

    \draw[blk] (-0.9, 1.1) rectangle (0.9, -0.7);
    \node at (0, 0.2) {$H_N$};

    \draw[blk] (0.9, -1.9) -- (0.9, -0.7) -- (2.2, -0.7);
    \node at (1.55, -1.3) {$H_+$};

    \node[text=red!80!black] at (-0.68, 1.32) {$\lambda$};
    \node[text=red!80!black] at (-1.12, 0.88) {$\lambda$};
    \node[text=red!80!black] at (1.12, -0.48) {$\lambda$};
    \node[text=red!80!black] at (0.68, -0.92) {$\lambda$};

    \node at (0, -2.55) {$H_{\rm c}$};
\end{scope}

\node at (11.7, -5.0) {\Large $=$};

\node (M6) at (13.9, -5.0) {$
\begin{pmatrix}
\ddots & \ddots &        &        \\
\ddots & q_{-1}^2 & \lambda &      \\
       & \lambda  & q_0^2   & \ddots \\
       &          & \ddots  & \ddots
\end{pmatrix}
$};
\node at (13.9, -7.55) {$H_{\rm c}$};

\end{tikzpicture}%
}
\caption{From the discrete model $H_{\rm d,\ep}$ to the continuum $H_{\rm c}$.
(1) Replace $E_\ep(q_n)$ by $q_n^2$ on the diagonal to obtain the periodic matrix $H_N^{\rm per}$;
(2) remove the cyclic corner entries (highlighted in red) to obtain the tridiagonal truncation $H_N$;
(3) attach the semi-infinite exterior blocks $H_\pm$ to form $H_-\oplus H_N\oplus H_+$;
(4) restore the four nearest-neighbor couplings $\lambda$ between $H_-$, $H_N$, and $H_+$ to recover $H_{\rm c}$.}
\label{fig:Hc}
\end{figure}
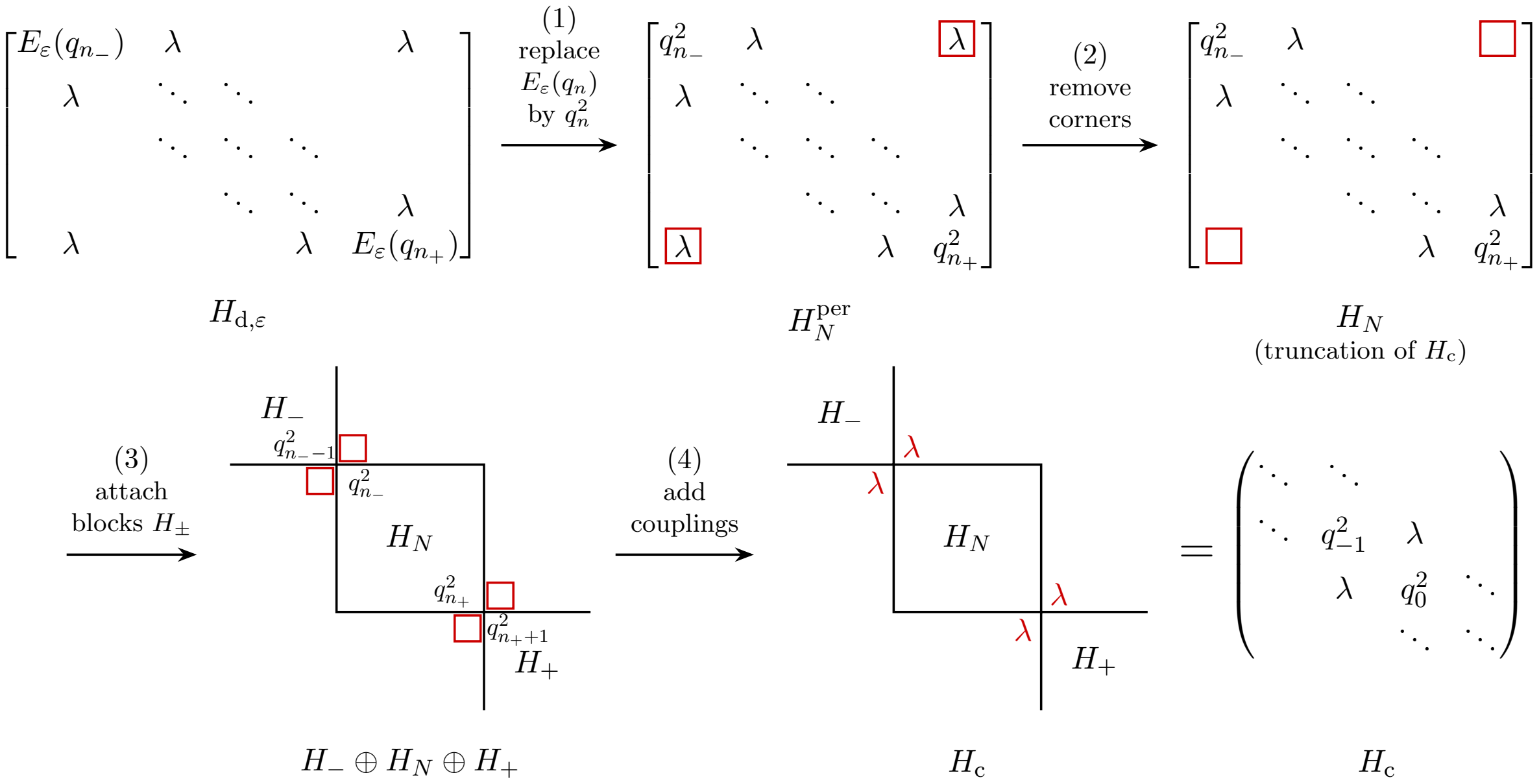

This strategy is outlined in Figure~\ref{fig:Hc}.

Step (1). We have $H_{\rm d,\ep}(\xi)\leq H_N^{\rm per}(\xi)$ and
$[H_N^{\rm per}(\xi)-H_{\rm d,\ep}(\xi)]_{nn}
\leq\ep^2q_n^4/12$. Thus, by Lemma~\ref{lem:bracketing},
\begin{align}
    &\big|\ep_j(H_{\rm d,\ep}(\xi))
          -\ep_j(H_N^{\rm per}(\xi))\big|\nonumber\\
    &\qquad\leq \frac{\ep^2}{12}
       \max_{\substack{v\in V_j\\\|v\|=1}}\|D_Nv\|^2,
    \label{eq:comparison-step-one-prelim}
\end{align}
where $V_j=\mathrm{span}\{\psi_1,\ldots,\psi_j\}$ is the span
of the first $j$ eigenvectors of $H_{\rm d,\ep}(\xi)$, and
$D_N=\operatorname{diag}_{n\in I_N}(q_n^2)$. For $v\in V_j$ with
$\|v\|=1$, the dispersion bound from the Bloch representation gives
\begin{align*}
    \|D_Nv\|
    &\leq C\|D_{\rm d,\ep}v\|\\
    &\leq C\big(\|H_{\rm d,\ep}v\|+2|\lambda|\big)\\
    &\leq C_\lambda(j+1)^2,
\end{align*}
where $D_{\rm d,\ep}=\operatorname{diag}_{n\in I_N}
(E_\ep(q_n))$. The last inequality follows from the uniform
eigenvalue bounds above (and the corresponding upper bound given
by the $j$ Fourier modes nearest to zero). Thus
\begin{equation}
    \big|\ep_j(H_{\rm d,\ep})-\ep_j(H_N^{\rm per})\big|
    \leq C_\lambda\ep^2(j+1)^4.
    \label{eq:comparison-step-one}
\end{equation}

Step (2). Let $P$ be the orthogonal projection onto the two
endpoints $n_-,n_+$. The difference $H_N^{\rm per}-H_N$ consists
of the two corner couplings, so
\[
    H_N-|\lambda|P\leq H_N,H_N^{\rm per}\leq H_N+|\lambda|P.
\]
Applying Lemma~\ref{lem:bracketing},
\begin{align}
    \left|\ep_j(H_N^{\rm per})-\ep_j(H_N)\right|
    &\leq2|\lambda|
      \max_{\substack{v\in V_j\\\|v\|=1}}(v,Pv),
    \label{eq:comparison-step-two-prelim}
\end{align}
where $V_j$ is the span of the first $j$ eigenvectors of
$L:=H_N-|\lambda|P$. Let $L\psi_i=\ep_i(L)\psi_i$,
$\|\psi_i\|=1$, $i\leq j_0$. By the min--max principle,
\[
    \ep_i(L)\leq\pi^2(j_0+1)^2+2|\lambda|.
\]
Since $|q_{n_-}|,|q_{n_+}|\geq\pi(N-3)$ and
$j_0=\lfloor N/4\rfloor$, for sufficiently large $N$,
\[
    q_{n_\pm}^2-|\lambda|-\ep_i(L)\geq cN^2,
    \qquad i\leq j_0,
\]
with $c>0$ independent of $N$, $i$, and $\xi$. The eigenvalue
equations at the two endpoints give
\[
    \big(q_{n_\pm}^2-|\lambda|-\ep_i(L)\big)
      [\psi_i]_{n_\pm}
    =-\lambda[\psi_i]_{n_\pm\mp1}.
\]
Hence $|[\psi_i]_{n_-}|+|[\psi_i]_{n_+}|
\leq C_\lambda N^{-2}$. For any normalized
$v=\sum_{i\leq j}\alpha_i\psi_i\in V_j$,
Cauchy--Schwarz yields
\[
    (v,Pv)=\|Pv\|^2
    \leq\sum_{i\leq j}\|P\psi_i\|^2
    \leq C_\lambda jN^{-4}.
\]
Consequently,
\begin{equation}
    \left|\ep_j(H_N^{\rm per})-\ep_j(H_N)\right|
    \leq C_\lambda jN^{-4},\qquad j\leq j_0.
    \label{eq:comparison-step-two}
\end{equation}
The stronger bound obtained by the Combes--Thomas argument is stated in
Corollary~\ref{cor:CT-comparison} in the Appendix.

Step (3). Consider $H_-\oplus H_N\oplus H_+$, where
$H_\pm$ are the restrictions of the continuum Fourier operator
to the indices $n<n_-$ and $n>n_+$, with the couplings to $H_N$
removed. Since $|q_n|\geq\pi(N-1)$ on either exterior block,
\[
    \inf\sigma(H_\pm)\geq\pi^2(N-1)^2-2|\lambda|.
\]
On the other hand,
$\ep_{j_0}(H_N)\leq\pi^2(j_0+1)^2+2|\lambda|$.
For sufficiently large $N$ the latter is strictly below both
exterior spectra, and therefore
\begin{equation}
    \ep_j(H_-\oplus H_N\oplus H_+)=\ep_j(H_N),
    \qquad j\leq j_0.
    \label{eq:comparison-step-three}
\end{equation}

Step (4). Let $P$ now be the orthogonal projection onto the four
sites $\{n_--1,n_-,n_+,n_++1\}$. The difference
$\Gamma:=H_{\rm c}-(H_-\oplus H_N\oplus H_+)$ consists of
two couplings between the middle and exterior blocks. Hence
\begin{align*}
    H_-\oplus H_N\oplus H_+-|\lambda|P
    &\leq H_{\rm c}\\
    &\leq H_-\oplus H_N\oplus H_++|\lambda|P.
\end{align*}
Applying Lemma~\ref{lem:bracketing}, we obtain
\begin{align}
    &\left|\ep_j(H_{\rm c})
    -\ep_j(H_-\oplus H_N\oplus H_+)\right|\nonumber\\
    &\qquad\leq2|\lambda|
      \max_{\substack{v\in V_j\\\|v\|=1}}(v,Pv),
    \label{eq:comparison-step-four-prelim}
\end{align}
where $V_j$ is the span of the first $j$ eigenvectors of
$L_4:=H_-\oplus H_N\oplus H_+-|\lambda|P$.
The operators in this comparison have compact resolvents and the
same quadratic-form domain
\[
    Q_\xi=\bigg\{v\in\ell^2(\Z):
          \sum_{n\in\Z}q_n^2|v_n|^2<\infty\bigg\},
\]
since they are bounded perturbations of
$\operatorname{diag}_{n\in\Z}(q_n^2)$. Thus the bracketing
lemma applies in the quadratic-form sense.

The lower operator $L_4$ is still block diagonal. Its middle block
is exactly $H_N-|\lambda|P_\partial$, where $P_\partial$ denotes
the projection onto $n_-,n_+$, and the exterior blocks have
spectrum bounded below by $\pi^2(N-1)^2-3|\lambda|$.
The separation established in Step (3), with this additional
bounded diagonal perturbation, implies that the first $j_0$
eigenvectors of $L_4$ are supported in its middle block.
Their boundary components are therefore bounded by the estimate
proved in Step (2). Consequently,
\begin{equation}
    \left|\ep_j(H_{\rm c})
      -\ep_j(H_-\oplus H_N\oplus H_+)\right|
    \leq C_\lambda jN^{-4},\qquad j\leq j_0.
    \label{eq:comparison-step-four}
\end{equation}
Combining the four comparisons yields
\eqref{eq:pf-low-eigenvalue-comparison} for $j\leq j_0$.
Returning to \cref{pf-1}, the low-energy contribution is bounded by
\begin{align*}
    &C_K\sum_{j\leq j_0}(j+1)^{-5-2\delta}
    \big(\ep^2(j+1)^4+j\ep^4\big)\\
    &\qquad\leq C_K\ep^2
       \sum_{j\geq1}(j+1)^{-1-2\delta}
       +C_K\ep^4
       \sum_{j\geq1}j(j+1)^{-5-2\delta}\\
    &\qquad\leq C_K\ep^2,
\end{align*}
%\jtc{clearer to put $\ep^4$ instead of $N^{-4}$?}
since $\delta>0$ and $N=\ep^{-1}$. Choose $\ep_0$ so that
$N=\ep^{-1}$ satisfies the large-$N$ conditions in Steps (2)--(4),
as well as the bounds used above. Together with the
high-energy bound, this gives
\[
    \sup_{E\in K}
    \big|\mathcal O(E)-\mathcal O_\ep(E)\big|
    \leq C_K\ep^2,
\]
as claimed.

\subsection{Decay rates for general observables}
\label{sec:general-observables}

The proof of \Cref{thm:1} also gives \eqref{eq:decay-rates}.
More generally, suppose that
$|O(x)|\lesssim\braket{x}^{-s}$ and
$|O'(x)|\lesssim\braket{x}^{-t}$, where
$s>\frac12$ and $t>\frac32$. The quadratic eigenvalue bounds,
\eqref{eq:pf-low-eigenvalue-comparison}, and the splitting in
\cref{pf-1} imply, uniformly for $E\in K$,
\begin{align*}
    |\mathcal O(E)-\mathcal O_\ep(E)|
    &\leq C_K\ep^2\sum_{j\leq j_0}(j+1)^{4-2t}
        + C_K\ep^4\sum_{j\leq j_0}j(j+1)^{-2t}\\
    &\quad+C_K\sum_{j>j_0}(j+1)^{-2s}.
\end{align*}
The second sum is bounded independently of $j_0$ because
$t>\frac32$. Since $j_0=\lfloor N/4\rfloor$ and
$N=\ep^{-1}$, the first term is bounded by
\[
C_K
\begin{cases}
    \ep^{2t-3}, & \frac32<t<\frac52,\\[2pt]
    \ep^2\log(1/\ep), & t=\frac52,\\[2pt]
    \ep^2, & t>\frac52,
\end{cases}
\]
and the last term is $O(\ep^{2s-1})$. Taking $t=s+1$ proves \eqref{eq:decay-rates}.

\subsection{Proof of the Laplacian remark}
\label{sec:s-sharp}

For $\lambda=0$, the continuum and discrete Fourier multipliers are
$q^2$, $q\in\R$, and
$E_\ep(q)=4\ep^{-2}\sin^2(\ep q/2)$,
$q\in[-\pi/\ep,\pi/\ep)$, respectively. Their DOS measures are
the pushforwards of $\mathrm dq/(2\pi)$ under these dispersion
relations. Changing variables gives the densities
\begin{align*}
    \rho(t)&=\frac{\bm1_{(0,\infty)}(t)}{2\pi\sqrt t},\\
    \rho_\ep(t)&=\frac{\bm1_{(0,4\ep^{-2})}(t)}
        {2\pi\sqrt t\sqrt{1-\ep^2t/4}}.
\end{align*}

Suppose $|O(x)|\leq C\braket{x}^{-s}$ for $s>\frac12$.
For a compact $K\subset\R$, uniformly for $E\in K$ and $t\geq0$,
$|O(E-t)|\leq C_K(1+t)^{-s}$. Splitting at the upper edge
of the discrete band, we have
\begin{align}
    |\mathcal O_\ep(E)-\mathcal O(E)|
    &\leq C_K\int_0^{4\ep^{-2}}(1+t)^{-s}
        |\rho_\ep(t)-\rho(t)|\,\mathrm dt\nonumber\\
    &\quad+C_K\int_{4\ep^{-2}}^\infty
        (1+t)^{-s}\rho(t)\,\mathrm dt.
    \label{eq:laplacian-density-split}
\end{align}

For $0<t\leq2\ep^{-2}$, set $u=\ep^2t/4\in[0,1/2]$.
Since $0\leq(1-u)^{-1/2}-1\leq Cu$ on this interval,
\[
    0\leq\rho_\ep(t)-\rho(t)
    =\frac{(1-u)^{-1/2}-1}{2\pi\sqrt t}
    \leq C\ep^2\sqrt t.
\]
Consequently,
\begin{align}
    \int_0^{2\ep^{-2}}(1+t)^{-s}
        |\rho_\ep(t)-\rho(t)|\,\mathrm dt
    &\leq C\ep^2\left(1+
        \int_1^{2\ep^{-2}}t^{1/2-s}\,\mathrm dt\right)
        \nonumber\\
    &\leq C_s r_s(\ep).
    \label{eq:laplacian-bulk}
\end{align}
Indeed, the last expression is $O(\ep^{2s-1})$ when
$\frac12<s<\frac32$, $O(\ep^2\log(1/\ep))$ when
$s=\frac32$, and $O(\ep^2)$ when $s>\frac32$.

For $2\ep^{-2}\leq t\leq4\ep^{-2}$, use
$|\rho_\ep-\rho|\leq\rho_\ep+\rho$ and
$(1+t)^{-s}\leq C_s\ep^{2s}$. Direct integration yields
\[
    \int_{2\ep^{-2}}^{4\ep^{-2}}\rho_\ep(t)\,\mathrm dt
    =\frac1{2\ep},\qquad
    \int_{2\ep^{-2}}^{4\ep^{-2}}\rho(t)\,\mathrm dt
    =\frac{2-\sqrt2}{\pi\ep}.
\]
Hence the upper-band contribution satisfies
\begin{equation}
    \int_{2\ep^{-2}}^{4\ep^{-2}}(1+t)^{-s}
        |\rho_\ep(t)-\rho(t)|\,\mathrm dt
    \leq C_s\ep^{2s-1}.
    \label{eq:laplacian-edge}
\end{equation}
The continuum contribution beyond the discrete band obeys
\begin{equation}
    \int_{4\ep^{-2}}^\infty(1+t)^{-s}\rho(t)\,\mathrm dt
    \leq C_s\int_{4\ep^{-2}}^\infty
        t^{-s-1/2}\,\mathrm dt
    \leq C_s\ep^{2s-1},
    \label{eq:laplacian-tail}
\end{equation}
where $s>\frac12$. Combining
\eqref{eq:laplacian-density-split}--\eqref{eq:laplacian-tail}
gives the derivative-free estimate in \Cref{rem:laplacian}.

To establish the critical logarithmic term, take
$O(x)=\braket{x}^{-3/2}$ and $E=0$. For
$0<t\leq2\ep^{-2}$, the expansion
$(1-u)^{-1/2}=1+u/2+O(u^2)$, uniform for
$0\leq u\leq1/2$, gives
\[
    \rho_\ep(t)-\rho(t)
    =\frac{\ep^2}{16\pi}\sqrt t
       +O(\ep^4t^{3/2}).
\]
The contribution of the remainder is $O(\ep^2)$, since
\[
    \ep^4\int_0^{2\ep^{-2}}
        t^{3/2}(1+t^2)^{-3/4}\,\mathrm dt
    \leq C\ep^4(1+\ep^{-2})=O(\ep^2).
\]
Moreover,
\[
    \int_0^{2\ep^{-2}}
        \sqrt t(1+t^2)^{-3/4}\,\mathrm dt
    =2\log(1/\ep)+O(1),
\]
because the integrand is $t^{-1}+O(t^{-3})$ for
$t\geq1$. Thus the bulk contribution is
$\ep^2\log(1/\ep)/(8\pi)+O(\ep^2)$.
The upper-band and continuum-tail contributions are
$O(\ep^2)$ by \eqref{eq:laplacian-edge} and
\eqref{eq:laplacian-tail}. We conclude that
\begin{equation}
    \mathcal O_\ep(0)-\mathcal O(0)
    =\frac{\ep^2}{8\pi}\log(1/\ep)+O(\ep^2).
    \label{eq:laplacian-critical-example}
\end{equation}
In particular, the logarithmic factor is attained at
$s=\frac32$; this kernel has
$|O'(x)|\lesssim\braket{x}^{-5/2}$, without the extra
$\delta>0$ required in \Cref{thm:1}.

Finally, let $s>\frac32$, $O(x)=\braket{x}^{-s}$, and
$E=0$. For each fixed $t>0$,
\[
    \ep^{-2}(\rho_\ep(t)-\rho(t))
    \longrightarrow\frac{\sqrt t}{16\pi}.
\]
On $0<t\leq2\ep^{-2}$, the same quantity lies between
$0$ and $C\sqrt t$. Since
$\sqrt t(1+t^2)^{-s/2}\in L^1(0,\infty)$ for
$s>\frac32$, dominated convergence applies to the bulk
integral divided by $\ep^2$. By
\eqref{eq:laplacian-edge}--\eqref{eq:laplacian-tail},
the other contributions are
$O(\ep^{2s-1})=o(\ep^2)$. Therefore
\begin{equation}
    \lim_{\ep\to0,\ \ep^{-1}\in\mathbb N}
    \frac{\mathcal O_\ep(0)-\mathcal O(0)}{\ep^2}
    =\frac1{16\pi}\int_0^\infty
        \frac{\sqrt t}{(1+t^2)^{s/2}}\,\mathrm dt>0.
    \label{eq:laplacian-second-order-sharp}
\end{equation}
This gives a nonzero second-order coefficient for the
stated family of kernels.

\subsection{Dependence on the Lorentzian width}
\label{sec:Lorentzian}

We prove the $\eta$-dependent estimates in
Remark~\ref{rem:Lorentzian}. For
\[
    L_\eta(x)=\frac{\eta}{\pi(\eta^2+x^2)},\qquad
    L_\eta'(x)=-\frac{2\eta x}{\pi(\eta^2+x^2)^2},
\]
we have
\[
    \|L_\eta'\|_\infty\leq C\eta^{-2},\qquad
    |L_\eta(x)|\leq\frac{\eta}{\pi x^2},\qquad
    |L_\eta'(x)|\leq\frac{2\eta}{\pi|x|^3}
    \quad(x\ne0).
\]
Fix a compact $K\subset\R$ and $0<\eta\leq1$.
By \eqref{eq:pf-spectral-growth}, there are
$j_*\geq1$ and $c_K>0$, depending only on $K$ and
$\lambda$, such that, for $j\geq j_*$, both
$\ep_j(H_{\rm c}(\xi))$ and
$\ep_j(H_{\rm d,\ep}(\xi))$ (when $j\leq N$)
exceed every $E\in K$ by at least $c_K(j+1)^2$.
The same holds for every point $z$ between these
eigenvalues. Therefore
\[
    \sup_{z\in[\ep_j(H_{\rm c}(\xi)), \ep_j(H_{\rm d,\ep}(\xi))]}
    |L_\eta'(E-z)|
    \leq
    \begin{cases}
        C\eta^{-2}, & j<j_*,\\
        C_K\eta(j+1)^{-6}, & j\geq j_*.
    \end{cases}
\]
%\jtc{put $z\in [\ep_j(H_{\rm c}(\xi)), \ep_j(H_{\rm d,\ep}(\xi))]$ instead?}

For sufficiently large $N$, independent of $\eta$,
$j_0=\lfloor N/4\rfloor\geq j_*$. Applying the
fundamental theorem of calculus and
\eqref{eq:pf-low-eigenvalue-comparison}, the part with
$j\leq j_0$ is bounded by
\begin{align*}
    C_{K,\lambda}\Bigg[&
        \eta^{-2}\ep^2\sum_{j<j_*}(j+1)^4
        +\eta\ep^2\sum_{j\geq j_*}(j+1)^{-2}\\
        &+\eta^{-2}\ep^4\sum_{j<j_*}j
        +\eta\ep^4\sum_{j\geq j_*}j(j+1)^{-6}
    \Bigg]
    \leq C_{K,\lambda}\eta^{-2}\ep^2.
\end{align*}
The sums in this display are restricted to $j\leq j_0$;
they are uniformly bounded because $j_*$ is fixed and
the two infinite series converge.

For $j>j_0$, spectral growth and the bound on
$L_\eta$ give
\[
    |L_\eta(E-\ep_j(H(\xi)))|
    \leq C_K\eta(j+1)^{-4},
\]
for either fiber (with $j\leq N$ for the discrete one).
Consequently, the two high-energy tails contribute at most
\[
    C_{K,\lambda}\eta\sum_{j>j_0}(j+1)^{-4}
    \leq C_{K,\lambda}\eta j_0^{-3}
    \leq C_{K,\lambda}\eta\ep^3.
\]
Since $0<\eta\leq1$ and $0<\ep\leq1$, this is bounded
by $C_{K,\lambda}\eta^{-2}\ep^2$. Thus
\[
    \|\mathcal O_\ep-\mathcal O\|_{L^\infty(K)}
    \leq C_{K,\lambda}\eta^{-2}\ep^2,
    \qquad 0<\eta\leq1,
\]
with an admissible upper bound on $\ep$ independent of $\eta$.

For $\lambda=0$, the explicit DOS densities yield a bound
uniform in $\eta$. In the bulk, the integrand is
nonnegative and \eqref{eq:laplacian-bulk} gives the estimate
\[
    C\ep^2\int_0^{2\ep^{-2}}
        \sqrt t\,L_\eta(E-t)\,\mathrm dt.
\]
Set $B=1+\sup_{E\in K}|E|$ and take $\ep$ small enough
that $2\ep^{-2}\geq2B$. On $[0,2B]$, we use
$\sqrt t\leq\sqrt{2B}$ and
$\int_\R L_\eta(x)\,\mathrm dx=1$. For $t\geq2B$,
$|E-t|\geq t/2$ and hence
$L_\eta(E-t)\leq C\eta t^{-2}$. It follows that
\begin{align*}
    \int_0^{2\ep^{-2}}
        \sqrt t\,L_\eta(E-t)\,\mathrm dt
    &\leq\sqrt{2B}
        \int_0^{2B}L_\eta(E-t)\,\mathrm dt
        +C\eta\int_{2B}^\infty t^{-3/2}\,\mathrm dt\\
    &\leq C_K,
\end{align*}
uniformly in $E\in K$ and $0<\eta\leq1$.

On the upper-band interval, the same lower bound
$|E-t|\geq t/2$ gives
$L_\eta(E-t)\leq C_K\eta\ep^4$ for
$2\ep^{-2}\leq t\leq4\ep^{-2}$. Together with
\eqref{eq:laplacian-edge}'s integrated density bounds,
this yields
\[
    \int_{2\ep^{-2}}^{4\ep^{-2}}
        L_\eta(E-t)|\rho_\ep(t)-\rho(t)|\,\mathrm dt
    \leq C_K\eta\ep^3.
\]
For the continuum tail,
\[
    \int_{4\ep^{-2}}^\infty
        L_\eta(E-t)\rho(t)\,\mathrm dt
    \leq C_K\eta\int_{4\ep^{-2}}^\infty
        t^{-5/2}\,\mathrm dt
    \leq C_K\eta\ep^3.
\]
Combining these estimates proves
\[
    \sup_{0<\eta\leq1}
    \|\mathcal O_\ep-\mathcal O\|_{L^\infty(K)}
    \leq C_K\ep^2
\]
for all sufficiently small admissible $\ep$.

\section*{Acknowledgements}
We gratefully acknowledge stimulating discussions with Peter Hofhansel and Alexander Watson.

\section*{Data availability}
The code that produces the figures in this paper is available at \cite{Guo-code}.

\bibliographystyle{siam}
\bibliography{bib}

@misc{Guo-code,
  author       = {Guo, Lanqi},
  title        = {Numerical experiments for discrete-to-continuum convergence of spectral observables for {M}athieu operators},
  year         = {2026},
  publisher    = {GitHub},
  journal      = {GitHub repository},
  howpublished = {\url{https://github.com/Lanqi-Guo/mathieu-spectral-observables}}
}

@misc{HofhanselWatson2025,
  author = {Peter Hofhansel and Alexander B. Watson},
  title = {Discrete-to-continuum convergence of the density of states for {Mathieu}'s equation},
  year = {2025},
  note = {arXiv:2512.12039v1},
  eprint = {2512.12039},
  archivePrefix = {arXiv},
  primaryClass = {math.NA},
  url = {https://arxiv.org/abs/2512.12039v1}
}

@article{NakamuraTadano2021,
  author = {Shu Nakamura and Yukihide Tadano},
  title = {On a continuum limit of discrete {Schr\"odinger} operators on square lattice},
  journal = {Journal of Spectral Theory},
  volume = {11},
  number = {1},
  pages = {355--367},
  year = {2021},
  doi = {10.4171/JST/343}
}

@article{IsozakiJensen2022,
  author = {Hiroshi Isozaki and Arne Jensen},
  title = {Continuum limit for lattice {Schr\"odinger} operators},
  journal = {Reviews in Mathematical Physics},
  volume = {34},
  number = {2},
  pages = {2250001},
  year = {2022},
  doi = {10.1142/S0129055X22500015},
  eprint = {2006.00854},
  archivePrefix = {arXiv}
}

@article{MassattLuskinOrtner2017,
  author = {Daniel Massatt and Mitchell Luskin and Christoph Ortner},
  title = {Electronic Density of States for Incommensurate Layers},
  journal = {Multiscale Modeling \& Simulation},
  volume = {15},
  number = {1},
  pages = {476--499},
  year = {2017},
  doi = {10.1137/16M1088363}
}

@article{MassattCarrLuskinOrtner2018,
  author = {Daniel Massatt and Stephen Carr and Mitchell Luskin and Christoph Ortner},
  title = {Incommensurate Heterostructures in Momentum Space},
  journal = {Multiscale Modeling \& Simulation},
  volume = {16},
  number = {1},
  pages = {429--451},
  year = {2018},
  doi = {10.1137/17M1141035}
}

@article{LoringLuWatson2021,
  author = {Terry A. Loring and Jianfeng Lu and Alexander B. Watson},
  title = {Locality of the windowed local density of states},
  journal = {Numerische Mathematik},
  volume = {156},
  number = {2},
  pages = {741--775},
  year = {2024},
  doi = {10.1007/s00211-024-01400-3},
  eprint = {2101.00272},
  archivePrefix = {arXiv},
  url = {https://arxiv.org/abs/2101.00272}
}

@article{CancesMassattMengPolackQuan2025,
  author = {Eric Canc{\`e}s and Daniel Massatt
            and Long Meng and {\'E}tienne Polack
            and Xue Quan},
  title = {Numerical Computation of the Density of
           States of Aperiodic Multiscale
           {S}chr{\"o}dinger Operators},
  journal = {SIAM Journal on Scientific Computing},
  volume = {48},
  number = {5},
  pages = {B872--B896},
  year = {2026},
  doi = {10.1137/25M1813317}
}

@book{Kuchment1993,
  author = {Peter Kuchment},
  title = {Floquet Theory for Partial Differential Equations},
  series = {Operator Theory: Advances and Applications},
  publisher = {Birkh\"auser},
  volume = {60},
  year = {1993},
  doi = {10.1007/978-3-0348-8573-7}
}

@article{CombesThomas1973,
  author = {J.-M. Combes and L. Thomas},
  title = {Asymptotic behaviour of eigenfunctions for multiparticle {Schr\"odinger} operators},
  journal = {Communications in Mathematical Physics},
  volume = {34},
  number = {4},
  pages = {251--270},
  year = {1973},
  doi = {10.1007/BF01646473}
}

@article{PaineDeHoogAnderssen1981,
  author = {J. W. Paine and F. R. de Hoog and R. S. Anderssen},
  title = {On the correction of finite difference eigenvalue approximations for {Sturm--Liouville} problems},
  journal = {Computing},
  volume = {26},
  number = {2},
  pages = {123--139},
  year = {1981},
  doi = {10.1007/BF02241779}
}

@article{Andrew1989,
  author = {Alan L. Andrew},
  title = {Correction of finite difference eigenvalues of periodic {Sturm--Liouville} problems},
  journal = {Journal of the Australian Mathematical Society, Series B},
  volume = {30},
  number = {4},
  pages = {460--469},
  year = {1989},
  doi = {10.1017/S0334270000006391}
}

\appendix
\section{An alternative boundary estimate using Combes--Thomas}
\label{sec:app}

In Steps (2) and (4) of the proof of \Cref{thm:1},
the eigenvalue comparisons rely on the small boundary
components of low-energy eigenvectors. The elementary
estimates used there give errors of $O(jN^{-4})$.
Here, we use a Combes--Thomas estimate~\cite{CombesThomas1973} to obtain the
stronger boundary decay $O(e^{-cN\log N})$, leading to
eigenvalue errors of $O(je^{-2cN\log N})$.

\begin{lemma}\label{lem:CT}
    Let $T$ be a real symmetric tridiagonal matrix on $\ell^2(I)$ with diagonal $(d_n)$ and constant off-diagonal $\lambda$.
    %act on a finite interval $I\subset\Z$. 
    For
    $|\lambda|>0$ and $z\in\C$ with
    $\gamma:=\dist(z,\sigma(T))>0$, we have
    \begin{align}
        |(z-T)^{-1}_{mn}|\leq C_{\rm CT}e^{-\theta_{\rm CT}|m-n|}.
        \label{eq:CT}
    \end{align}
    with $C_{\rm CT}=2/\gamma$ and
    $\theta_{\rm CT}=\mathrm{sinh}^{-1}\bigl(\gamma/(4|\lambda|)\bigr)$.
    Moreover, if $\eta:=\min_{n\in I}|z-d_n|>2|\lambda|$
    (which implies $\gamma\geq\eta-2|\lambda|>0$), we have
    \cref{eq:CT} with $C_{\rm CT}=(\eta-2|\lambda|)^{-1}$
    and $\theta_{\rm CT}=\log\bigl(\eta/(2|\lambda|)\bigr)$.
    When $\lambda=0$, $T$ is diagonal and the corresponding
    off-diagonal resolvent entries vanish.
\end{lemma}
\begin{proof}
    Since $I$ is finite, the weight $(W_\theta v)_n=e^{\theta n}v_n$
    is bounded and invertible. Consider the twisted operator
    $T_\theta:=W_\theta TW_\theta^{-1}$. For real $\theta$,
    $\|T-T_\theta\|\leq2|\lambda|\sinh|\theta|$.
    Choosing $\theta=\pm\mathrm{sinh}^{-1}\bigl(\gamma/(4|\lambda|)\bigr)$
    makes this norm at most $\gamma/2$. As
    $\|(z-T)^{-1}\|=1/\gamma$, the resolvent Neumann series
    gives $\|(z-T_\theta)^{-1}\|\leq2/\gamma$.
    The identity
    $(z-T_\theta)^{-1}=W_\theta(z-T)^{-1}W_\theta^{-1}$,
    with the sign of $\theta$ chosen according to $m-n$,
    proves the first claim.

    Suppose now that $\eta>2|\lambda|$. Writing $T=D+B$,
    we have $\|(z-D)^{-1}B\|\leq2|\lambda|/\eta<1$, and
    \[
        (z-T)^{-1}=\sum_{k=0}^\infty
        \big((z-D)^{-1}B\big)^k(z-D)^{-1}.
    \]
    Since $B$ only connects neighboring indices, the $(m,n)$
    entry of the $k$-th term vanishes for $k<|m-n|$. Hence
    \begin{align}
        |(z-T)^{-1}_{mn}|
        &\leq\frac1\eta\sum_{k\geq|m-n|}
            \left(\frac{2|\lambda|}{\eta}\right)^k
        =\frac1{\eta-2|\lambda|}
            \left(\frac{2|\lambda|}{\eta}\right)^{|m-n|},
    \end{align}
    as claimed.
\end{proof}

As a direct corollary, we obtain the following estimate for the
decay of eigenvectors of tridiagonal operators:
\begin{corollary}\label{cor:CT}
    Suppose $T\psi=\nu\psi$ with $\|\psi\|\leq1$ and that
    $T_I$ is the restriction of $T$ to the finite interval
    $I=\{n_0,n_0+1,\ldots,n_1\}$. Define
    \[
        \gamma_I:=\dist(\nu,\sigma(T_I)),\qquad
        \eta_I:=\min_{n\in I}|\nu-d_n|.
    \]
    Assume $\gamma_I>0$, or, in particular,
    $\eta_I>2|\lambda|$. Then, for all $n\in I$,
    \begin{align}
        |\psi_n|\leq C_{\rm CT}|\lambda|\Big(
            |\psi_{n_0-1}|e^{-\theta_{\rm CT}(n-n_0)}
            +|\psi_{n_1+1}|e^{-\theta_{\rm CT}(n_1-n)}\Big),
    \end{align}
    where $C_{\rm CT}$ and $\theta_{\rm CT}$ are the constants
    from Lemma~\ref{lem:CT}, applied to $T_I$ at $z=\nu$.
    At an endpoint of the domain of $T$, a missing neighboring
    component is understood to be zero.
\end{corollary}
\begin{proof}
    The restriction $\psi_I$ of $\psi$ to $I$ satisfies
    \begin{align}
        (\nu-T_I)\psi_I
        &=T_{n_0,n_0-1}\psi_{n_0-1}\bm e_{n_0}
        +T_{n_1,n_1+1}\psi_{n_1+1}\bm e_{n_1},
    \end{align}
    on $\ell^2(I)$, where $[\bm e_n]_m=\delta_{nm}$.
    Since $\nu\not\in\sigma(T_I)$, we have
    \begin{align*}
        \psi_n
        &=(\nu-T_I)^{-1}_{n,n_0}T_{n_0,n_0-1}\psi_{n_0-1}\\
        &\quad+(\nu-T_I)^{-1}_{n,n_1}T_{n_1,n_1+1}\psi_{n_1+1}.
    \end{align*}
    We conclude by applying Lemma~\ref{lem:CT} to $T_I$.
\end{proof}

\begin{prop}\label{prop:CT-boundary}
    Fix $\lambda\geq0$. For sufficiently large
    $N=\ep^{-1}\in\mathbb N$, let $j_0=\lfloor N/4\rfloor$ and
    $L=H_N(\xi)-|\lambda|P$, where $P$ projects onto the endpoints
    $n_-,n_+$ of $I_N$. If
    \[
        L\psi_i=\ep_i(L)\psi_i,\qquad
        \|\psi_i\|=1,\qquad i\leq j_0,
    \]
    then there exist $C,c>0$, depending at most on $\lambda$,
    such that
    \begin{align}
        |[\psi_i]_{n_-}|+|[\psi_i]_{n_+}|
        \leq Ce^{-cN\log N},
        \label{eq:CT-boundary}
    \end{align}
    uniformly in $\xi\in\Gamma^\star$ and $i\leq j_0$.
\end{prop}

\begin{proof}
    For $\lambda=0$, $L$ is diagonal, and the low-energy
    eigenvectors have zero components at $n_-$ and $n_+$ for
    sufficiently large $N$. Assume henceforth that $\lambda>0$.
    Set $p:=\lceil N/3\rceil$ and choose the two finite intervals
    \[
        I_+:=\{p,\ldots,n_+\},\qquad
        I_-:=\{n_-,\ldots,-p\}.
    \]
    For all sufficiently large $N$, these intervals are nonempty.
    By the min--max principle, for $i\leq j_0$,
    \[
        \ep_i(L)\leq\pi^2(j_0+1)^2+2|\lambda|.
    \]
    If $n\in I_+\cup I_-$, then
    $|q_n|\geq\pi(2N/3-1)$. Denoting the diagonal entries of
    $L$ by $d_n=q_n^2-|\lambda|\bm1_{\{n_-,n_+\}}(n)$, we have
    \begin{align*}
        d_n-\ep_i(L)
        &\geq\pi^2\left[\left(\frac{2N}{3}-1\right)^2
              -\left(\frac N4+1\right)^2\right]
              -3|\lambda|.
    \end{align*}
    For $N\geq24$, the expression in brackets is at least
    $11N^2/36$. Thus, after choosing $N$ sufficiently large,
    \[
        \eta:=\min_{n\in I_+\cup I_-}|d_n-\ep_i(L)|
        \geq c_0N^2>2|\lambda|,
    \]
    with $c_0>0$ independent of $N,i,\xi$.

    Apply Corollary~\ref{cor:CT} to the restriction of $L$ to $I_+$.
    The right exterior neighbor is absent, and therefore
    \begin{align*}
        |[\psi_i]_{n_+}|
        &\leq\frac{|\lambda|}{\eta-2|\lambda|}
          \left(\frac{2|\lambda|}{\eta}\right)^{n_+-p}
          |[\psi_i]_{p-1}|\\
        &\leq\frac{|\lambda|}{\eta-2|\lambda|}
          \left(\frac{2|\lambda|}{\eta}\right)^{n_+-p}.
    \end{align*}
    For $N\geq24$ we have $n_+-p\geq N/12$, and for all
    sufficiently large $N$, $2|\lambda|/\eta\leq N^{-1}$.
    Hence
    \[
        |[\psi_i]_{n_+}|
        \leq CN^{-2}e^{-(N/12)\log N}.
    \]
    The argument on $I_-$ is identical, using the boundary
    component $[\psi_i]_{-p+1}$ and the estimate
    $-p-n_-\geq N/12$. The conclusion follows.
\end{proof}

\begin{corollary}\label{cor:CT-comparison}
    Under the assumptions of Proposition~\ref{prop:CT-boundary}, for
    $j\leq j_0$,
    \begin{align*}
        |\ep_j(H_N^{\rm per})-\ep_j(H_N)|
        &\leq Cj e^{-2cN\log N},\\
        |\ep_j(H_{\rm c})
          -\ep_j(H_-\oplus H_N\oplus H_+)|
        &\leq Cj e^{-2cN\log N},
    \end{align*}
    with $C,c>0$ independent of $N,j,\xi$.
\end{corollary}
\begin{proof}
    By Proposition~\ref{prop:CT-boundary} and Cauchy--Schwarz,
    the projection onto the endpoints satisfies
    \[
        \max_{\substack{v\in V_j\\\|v\|=1}}(v,Pv)
        \leq Cj e^{-2cN\log N},
    \]
    where $V_j$ is the span of the first $j$ eigenvectors
    of $H_N-|\lambda|P$. The first estimate follows from
    Lemma~\ref{lem:bracketing}. The lower operator in Step (4) remains
    block diagonal, and its first $j_0$ eigenvectors lie in
    the same middle block. The same estimate proves the second
    assertion.
\end{proof}

\end{document}